\documentclass[a4paper,cleveref,UKenglish,thm-restate]{lipics-v2021}

\hideLIPIcs  

\title{Parameterized Complexity of Cutwidth and Imbalance}

\usepackage{marvosym}
\usepackage{todonotes}

\usepackage{csquotes}
\usepackage{tikz}
\usetikzlibrary{shapes.geometric}
\usetikzlibrary{matrix}
\usepackage{subcaption}
\usepackage{caption}

\providecommand{\tw}{\operatorname{tw}}
\providecommand{\pw}{\operatorname{pw}}
\providecommand{\load}{\operatorname{load}}

\author{Klara Jacobsen}{Kiel University, Department of Computer Science,  Germany}{stu241490@mail.uni-kiel.de}{https://orcid.org/0009-0008-9910-1544}{}
\author{Klaus Jansen}{Kiel University, Department of Computer Science,  Germany}{kj@informatik.uni-kiel.de}{https://orcid.org/0000-0001-8358-6796}{}
\author{Lis Pirotton}{Kiel University, Department of Computer Science,  Germany}{lpi@informatik.uni-kiel.de}{https://orcid.org/0009-0001-4984-3696}{}
\author{Björn Schumacher}{Kiel University, Department of Computer Science,  Germany}{bsch@informatik.uni-kiel.de}{https://orcid.org/0000-0001-8358-6796}{}

\authorrunning{B. Schumacher, K. Jacobsen, K. Jansen and L. Pirotton} 

\Copyright{B. Schumacher, K. Jacobsen, K. Jansen and L. Pirotton} 

\ccsdesc{}

\keywords{integer linear programming, dynamic programming, parameterized complexity, cutwidth, twin cover, vertex integrity, neighborhood diversity, imbalance,} 

\category{} 

\funding{Funded by the Deutsche Forschungsgemeinschaft (DFG, German Research Foundation) – Project number 528381760.}

\acknowledgements{}

\nolinenumbers 

\EventEditors{John Q. Open and Joan R. Access}
\EventNoEds{2}
\EventLongTitle{42nd Conference on Very Important Topics (CVIT 2016)}
\EventShortTitle{CVIT 2016}
\EventAcronym{CVIT}
\EventYear{2016}
\EventDate{December 24--27, 2016}
\EventLocation{Little Whinging, United Kingdom}
\EventLogo{}
\SeriesVolume{42}
\ArticleNo{23}

\usepackage{amsmath}
\usepackage{amsthm}
\usepackage{amsfonts}
\usepackage{amssymb}
\usepackage{environ}
\usepackage{mathtools}
\usepackage{xspace}
\usepackage{xparse}
\usepackage{stackrel}

\newcommand{\cw}{\textsc{Cutwidth}\xspace}
\newcommand{\im}{\textsc{Imbalance}\xspace}
\DeclareDocumentCommand{\cwi}{ o g }{%
  \ensuremath{\mathbf{cw}%
    \IfValueT{#1}{_{#1}}%
    \IfValueT{#2}{(#2)}%
  }%
}

\newcommand{\bZ}{\mathbb{Z}}

\newcommand{\cI}{\mathcal{I}}
\newcommand{\cT}{\mathcal{T}}

\newcommand{\type}{T}
\newcommand{\cut}{\operatorname{cut}}
\newcommand{\rk}{r}
\newcommand{\Rk}{R}
\newcommand{\nd}{\operatorname{nd}}
\newcommand{\lplus}{{+}}
\newcommand{\lminus}{{-}}

\usepackage{tikz}
\usetikzlibrary{arrows.meta,positioning,calc,decorations.pathreplacing,fit,backgrounds}
\usepackage[Tol, keep-defaults]{colorblind}
\tikzset{
  vtx/.style={circle,draw,fill=white,inner sep=0pt,minimum size=5pt},
  avtx/.style={circle,draw,fill=blue!45,inner sep=0pt,minimum size=6pt},
  bvtx/.style={circle,draw,fill=orange!70,inner sep=0pt,minimum size=6pt},
  cvtx/.style={circle,draw,fill=green!50!black!60,inner sep=0pt,minimum size=6pt},
  wordbox/.style={draw,minimum height=6mm,inner sep=2pt,font=\small},
  >={Stealth[length=2mm]}
}

\usepackage{colonequals}

\DeclarePairedDelimiter\abs{\lvert}{\rvert}
\DeclarePairedDelimiter\norm{\lVert}{\rVert}
\DeclarePairedDelimiter\floor{\lfloor}{\rfloor}
\DeclarePairedDelimiter\ceil{\lceil}{\rceil}
\DeclarePairedDelimiter\paren{(}{)}
\DeclarePairedDelimiterX\setImpl[1]{\{}{\}}{#1}
\NewDocumentCommand\set{sO{}m>{\TrimSpaces}o}{
  \IfValueTF{#4}{
    \setImpl[#2]{#3 : \IfBooleanTF{#1}{\text{#4}}{#4}}
  }{
    \setImpl[#2]{#3}
  }
}

\DeclareDocumentCommand\tc{}{\ensuremath{\mathrm{tc}}}

\DeclareDocumentCommand\complexityclassfont{}{\sffamily}
\DeclareDocumentCommand\DeclareComplexityClass{mm}{\DeclareDocumentCommand{#1}{}{\textup{\complexityclassfont #2}\xspace}}
\DeclareComplexityClass\FPT{FPT}
\DeclareComplexityClass\XP{XP}
\DeclareComplexityClass\NP{NP}
\DeclareComplexityClass\coNP{coNP}
\definecolor{CatBlue}{HTML}{0072B2}
\definecolor{CatOrange}{HTML}{E69F00}
\definecolor{CatGreen}{HTML}{009E73}
\definecolor{CatPurple}{HTML}{CC79A7}
\definecolor{CatGrey}{HTML}{333333}

\begin{document}
\maketitle

\begin{abstract}
  \im and \cw are classical layout problems where, given a graph $G$, the goal is to find a linear ordering of the vertices such that a prescribed objective is minimized.
  We consider parameterized complexity of both problems and obtain the following results:
  We show that \cw is fixed-parameter tractable when parameterized by either vertex integrity or neighborhood diversity.
  We prove that both \im and \cw are $W[1]$-hard when parameterized by the twin-cover number. We further show that \im is $W[1]$-hard when parameterized by treedepth and that \cw is $W[1]$-hard when parameterized by treewidth plus maximum degree. Our hardness result for \cw also extends to \textsc{Pathwidth}.
  In particular, computing pathwidth is $W[1]$-hard when parameterized by treewidth.
\end{abstract}

\newpage
\section{Introduction}
Graph layout problems ask for a layout (linear ordering) of the vertices of a graph that optimizes some measure. Given a graph $G=(V,E)$ with $n=\abs{V}$ vertices, a \emph{layout} of $G$ is a sequence $\sigma=(v_1, \dots, v_n)$ containing every vertex of $G$ exactly once. We denote the set of all layouts of $G$ by $\Sigma(G)$. Two fundamental and prominent graph layout problems are \cw and \im.

For a layout $\sigma=(v_1,\dots,v_n)\in\Sigma(G)$ and $0\le t\le n$, let $P_t(\sigma)=\{v_1,\dots,v_t\}$ be the $t$-th prefix of $\sigma$, and for $P\subseteq V$ let $\cut(P)=\abs{E(P,V\setminus P)}$ be the number of edges leaving $P$. In the \cw problem, we seek a layout $\sigma\in\Sigma(G)$ that minimizes the maximum cut over all prefixes, i.e.,
\[
   \cwi{\sigma}=\max_{0\le t\le n}\cut(P_t(\sigma))
   \quad\text{and}\quad
   \cwi{G}=\min_{\sigma\in\Sigma(G)}\cwi{\sigma}.
\]
A layout $\sigma$ with $\cwi{\sigma}=\cwi{G}$ is \emph{optimal}.
\begin{definition}[\cw]
    Given a graph $G$, the \cw problem asks for a layout with $\cwi{\sigma}=\cwi{G}$.
\end{definition}

In the \im problem, we measure how evenly the neighbors of each vertex are distributed around it in the ordering. For a vertex $v\in V$ and a layout $\sigma\in\Sigma(G)$, let $N_L(v,\sigma)$ and $N_R(v,\sigma)$ denote the sets of neighbors of $v$ placed before and after $v$ in $\sigma$, respectively. The \emph{imbalance} of $v$ is $\cI(v,\sigma)=\abs[\big]{\abs{N_L(v,\sigma)}-\abs{N_R(v,\sigma)}}$, and the imbalance of $\sigma$ and of $G$ are
\[
   \cI(\sigma) = \sum_{v \in V}\cI(v, \sigma)
   \quad\text{and}\quad
   \cI(G) = \min_{\sigma \in \Sigma(G)}\cI(\sigma).
\]
A layout $\sigma$ with $\cI(\sigma)=\cI(G)$ is \emph{optimal}.
\begin{definition}[\im]
    Given a graph $G$, the \im problem asks for a layout with $\cI(\sigma)=\cI(G)$.
\end{definition}

Despite substantial progress on both problems, their parameterized complexity has remained unresolved for several structural graph parameters. In this paper, we investigate \cw and \im across a broad hierarchy of structural parameters, establishing both new algorithmic results and hardness bounds (highlighted in bold in \Cref{fig:parameterized-complexity}).
\begin{figure}[tp]
  \centering
  \tikzset{
    param/.style={minimum height=.5cm, font=\small, align=center,
                  rounded corners=2pt, semithick},
    fpt/.style={param, fill=CatBlue!16, draw=CatBlue!85!black},
    whard/.style={param, fill=CatOrange!15, draw=CatOrange!85!black},
    nphard/.style={param, fill=CatPurple!18, draw=CatPurple!85!black}
  }
  \begin{tikzpicture}[on grid, >={Stealth[round]}]
    \node[fpt] (vc) {vertex cover\\number \cite{FellowsLMRS08}};
    \node[fpt, left=5cm of vc] (ecc) {edge clique\\cover number \cite{gorzny22phd}};
    \node[fpt, below left=1.5cm and 1.9cm of vc] (rtc) {restricted twin\\cover number \cite{gorzny22phd}};
    \node[fpt, font={\small}, below right=1.5cm and 1.7cm of vc] (obtc) {\(\omega\)-bounded twin \\cover \cite{Jacobsen26}};
    \node[whard, below=1.5cm of rtc] (tc) {\textbf{twin cover number} \\{[\Cref{thm:tc}]}};
    \node[fpt, below =3cm of ecc] (nd) {\textbf{neighborhood}\\\textbf{diversity} \\ {[\Cref{thm:nd}]}};
    \node[whard, below=2.5cm of nd] (mw) {\textbf{modular width}};
    \node[fpt, font={\small}, below=1.5cm of obtc] (cvdo) {$\omega$\textbf{-bounded cluster}\\ \textbf{vertex deletion set}};
    \node[whard, below right=1.5cm and 0.2cm of tc] (cvd) {\textbf{cluster vertex}\\\textbf{deletion number}};
    \node[whard, font={\small}, below left=2cm and .5cm of cvd] (sd) {shrub-depth};
    \node[nphard, below =2cm of sd] (cw) {cliquewidth};

    \node[whard, font={\small}, above right=.5cm and 3.4cm of sd, align=center] (td) {treedepth\\ ~\cite{Jacobsen26}};
    \node[fpt, font={\small}, below=1.5cm of cvdo, align=center] (vi) {\textbf{vertex integrity}\\ {[\Cref{thm:vi}]}};
    \node[nphard, right=3cm of cw] (tw) {treewidth \cite{Monien88}};
    \node[nphard, above right=1.1cm and 1.3cm of tw] (pw) {pathwidth \cite{Monien88}};

    \node[whard, right=3cm of tw] (tcw) {\textbf{tree-cut width}};
    \node[whard, above right=2cm and 2cm of tcw] (twd) {\textbf{treewidth}\(+\Delta\) \\
    {[\Cref{thm:twd}]}};
    \node[fpt, right=5.28cm of vc] (ml) {max leaf\\number};
    \node[fpt, below left=2cm and 1.08cm of ml] (imb) {imbalance};
    \node[fpt, below right=2cm and 1.08cm of ml] (bw) {bandwidth};
    \node[fpt, below=2cm of imb] (cutw) {cutwidth\\\cite{Thilikos05_1}};
    \node[fpt, right=2.32cm of cutw] (pwd) {pathwidth\\\(+ \Delta\)};

    \begin{scope}[every path/.style={->, semithick, shorten >=2pt, shorten <=2pt}]
    \path
      (vc) edge (rtc) edge (obtc)
      (rtc) edge (tc) edge (nd)
      (obtc) edge (tc) edge (cvdo)
      (ecc) edge (nd)
      (nd) edge (mw) edge (sd)
      (mw) edge (cw)
      (sd) edge (cw)
      (tw) edge (cw)
      (tcw) edge (tw)
      (twd) edge (tcw)
      (bw) edge (cutw)
      (bw) edge (pwd)
      (ml) edge (bw) edge (imb)
      (imb) edge (cutw)
      (cutw) edge (pw)
      (cutw) edge (twd)
      (imb) edge (pwd)
      (td) edge (pw) edge (sd)
      (cvd) edge (sd)
      (vi) edge (td)
      (cvdo) edge (cvd) edge (vi)
      (tc) edge (cvd) edge (mw)
      (pw) edge (tw)
      (cutw) edge[<->] (pwd)
      (pwd) edge (pw) edge (twd);
    \end{scope}
  \end{tikzpicture}
  \par\medskip\nointerlineskip
  \hbox to \linewidth{\color{black!60}\dotfill}
  \medskip\nointerlineskip
  \begin{tikzpicture}[on grid, >={Stealth[round]}]
    \node[fpt] (vc) {vertex cover\\number \cite{FellowsLMRS08}};
    \node[fpt, left=5cm of vc] (ecc) {edge clique\\cover number};
    \node[fpt, below left=1.5cm and 1.75cm of vc] (rtc) {restricted twin\\cover number};
    \node[fpt, font={\small}, below right=1.5cm and 2cm of vc] (obtc) {\(\omega\)-bounded twin \\cover \cite{misra20}};
    \node[whard, below=1.5cm of rtc] (tc) {\textbf{twin cover number}\\ {[\cref{thm:tcn}]}};
    \node[fpt, below =3cm of ecc] (nd) {neighborhood\\diversity \cite{Bakken18}};
    \node[whard, below=2.5cm of nd] (mw) {\textbf{modular width} };
    \node[fpt, font={\small}, below=1.5cm of obtc] (cvdo) {$\omega$-bounded cluster\\ vertex deletion set};
    \node[whard, below right=1.5cm and .2cm of tc] (cvd) {\textbf{cluster vertex}\\\textbf{deletion number}};
    \node[whard, font={\small}, below left=2cm and .5cm of cvd] (sd) {\textbf{shrub-depth}};
    \node[whard, below =2.5cm of sd] (cw) {\textbf{cliquewidth}};
    \node[whard, font={\small}, above right=.5cm and 3.4cm of sd, align=center] (td) {\textbf{treedepth}\\ {[\cref{thm:td}]}};
    \node[fpt, font={\small}, below=1.5cm of cvdo, align=center] (vi) {vertex integrity\\ \cite{GimaHKKO22}};
    \node[whard, right=3cm of cw] (tw) {\textbf{treewidth}};
    \node[whard, above right=1.5cm and 1.3cm of tw] (pw) {\textbf{pathwidth}};

    \node[fpt, right=3cm of tw] (tcw) {tree-cut width \\ \cite{ganian22}};
    \node[fpt, above right=2cm and 2cm of tcw] (twd) {treewidth\\\(+\Delta\) \cite{LokshtanovMS13}};
    \node[fpt, right=5.42cm of vc] (ml) {max leaf\\number};
    \node[fpt, below left=2cm and 1.08cm of ml] (imb) {imbalance\\\cite{LokshtanovMS13}};
    \node[fpt, below right=2cm and 1.08cm of ml] (bw) {bandwidth};
    \node[fpt, below=2cm of imb] (cutw) {cutwidth};
    \node[fpt, right=2.32cm of cutw] (pwd) {pathwidth\\\(+ \Delta\) \cite{LokshtanovMS13}};

    \begin{scope}[every path/.style={->, semithick, shorten >=2pt, shorten <=2pt}]
    \path
      (vc) edge (rtc) edge (obtc)
      (rtc) edge (tc) edge (nd)
      (obtc) edge (tc) edge (cvdo)
      (ecc) edge (nd)
      (nd) edge (mw) edge (sd)
      (mw) edge (cw)
      (sd) edge (cw)
      (tw) edge (cw)
      (tcw) edge (tw)
      (twd) edge (tcw)
      (bw) edge (cutw)
      (bw) edge (pwd)
      (cutw) edge (pw)
      (cutw) edge (twd)
      (ml) edge (bw) edge (imb)
      (imb) edge (cutw)
      (imb) edge (pwd)
      (td) edge (pw) edge (sd)
      (cvd) edge (sd)
      (vi) edge (td)
      (cvdo) edge (cvd) edge (vi)
      (tc) edge (cvd) edge (mw)
      (pw) edge (tw)
      (cutw) edge[<->] (pwd)
      (pwd) edge (pw) edge (twd);
    \end{scope}
  \end{tikzpicture}
  \caption[Parameterized complexity of \cw and \im]{%
    Parameterized complexity of \cw (top) and \im (bottom).
    Arrows point to more general parameters. Hardness results follow the
    arrows. Tractability results follow them in reverse.
    All parameters marked with \protect\tikz[baseline=.05cm]\protect\draw[rounded corners=2pt, semithick, fill=CatBlue!16, draw=CatBlue!85!black] rectangle +(.3, .3); indicate fixed-parameter tractability. \protect\tikz[baseline=.05cm]\protect\draw[rounded corners=2pt, semithick, fill=CatOrange!15, draw=CatOrange!85!black] rectangle +(.3, .3); and \protect\tikz[baseline=.05cm]\protect\draw[rounded corners=2pt, semithick, fill=CatPurple!18, draw=CatPurple!85!black] rectangle +(.3, .3); indicate that the corresponding parameterized problems are \(W[1]\)-hard and \NP-hard, respectively. 
    Boldface marks results proved in this paper.
    The diagrams only focus on fixed-parameter tractability and hardness results, omitting membership in \XP, and are inspired by~\cite[Figure~1]{gima23} (see also \cite{Jacobsen26}).}
  \label{fig:parameterized-complexity}
\end{figure}

\subsection{Related Work}
Graph layout problems have been studied extensively due to their applications in areas such as VLSI design, graph drawing, and bioinformatics~\cite{Breuer77,Chung85,Leiserson80,blin08}.
For a general overview of graph layout problems, we refer to~\cite{DiazPS02}.

Despite their different objective functions, \cw and \im are closely related. Indeed, the imbalance of a vertex $v_t$ in a layout $\sigma$ is precisely the absolute difference between the sizes of the cuts immediately preceding and following $v_t$. Consequently, \cw minimizes the maximum value of the cut profile, whereas \im minimizes its total variation. Lokshtanov, Misra, and Saurabh~\cite{LokshtanovMS13} exploited this connection to show that
\[
    \tw(G) \leq \pw(G) \leq \cwi{G} \leq \frac{\cI(G)}{2}
    \qquad\text{and}\qquad
    \Delta(G) \leq \cI(G).
\]

Both problems are fixed-parameter tractable (\FPT) when parameterized by their respective solution values. Thilikos, Serna, and Bodlaender~\cite{Thilikos05_1} gave a linear-time \FPT algorithm for \cw, while Lokshtanov, Misra, and Saurabh~\cite{LokshtanovMS13} obtained a $2^{O(k\log k)}n^{O(1)}$-time algorithm for deciding whether a graph admits a layout of imbalance at most $k$.

In a seminal work, Fellows, Lokshtanov, Misra, Rosamond, and Saurabh~\cite{FellowsLMRS08} established the fixed-parameter tractability of several graph layout problems, including \cw and \im, when parameterized by the vertex cover number $k$. Subsequently,
Cygan, Lokshtanov, Pilipczuk, Pilipczuk, and Saurabh~\cite{CyganLPPS14} and Gorzny~\cite{Gorzny20} improved the running time to $2^k n^{O(1)}$ for \cw and \im, respectively. Interestingly, both problems fail to admit a polynomial kernel for this parameterization unless $\NP\subseteq\coNP/\mathrm{poly}$~\cite{CyganLPPS14,Gorzny20}.

These results motivated the investigation of more general structural parameters. Bakken~\cite{Bakken18} established that \im is \FPT when parameterized by neighborhood diversity and gave an \textsf{XP} algorithm for \cw under the same parameterization.
Furthermore, Gima, Hanaka, Kiyomi, Kobayashi, and Otachi~\cite{GimaHKKO22} proved that \im is \FPT when parameterized by vertex integrity.
For \cw, Gorzny~\cite{gorzny22phd} obtained \FPT algorithms
parameterized by the edge clique cover number and the restricted twin cover number.

The parameterization by twin cover has received particular attention for both problems. Gorzny and Buss~\cite{GorznyB19} proved that each problem admits an optimal layout in which every maximal set of true twins occurs consecutively. Based on this structural
observation, they claimed that both \cw and \im are \FPT when parameterized by the twin cover number. However, as pointed out by Misra and Mittal~\cite{misra20} and acknowledged by Gorzny~\cite{gorzny21note,gorzny22phd}, the proposed reduction to vertex cover was incorrect. Contracting each clique of true twins into a single vertex discards information about its size, which may affect the optimal placement of the clique in a layout. The structural observation itself remains valid.
Misra and Mittal~\cite{misra20} also established that \im belongs to \textsf{XP} when parameterized by the twin cover number and becomes \FPT when additionally parameterized by the maximum size $\omega$ of a clique outside the twin cover. They also showed that, for a succinct representation of the input graph, \im is already \NP-hard on graphs of twin cover number one.
For \cw, Jacobsen, Jansen, Pirotton, and Schumacher~\cite{Jacobsen26} recently established fixed-parameter tractability for $\omega$-bounded twin cover. They further obtained an \textsf{XP} algorithm parameterized by vertex integrity and proved $W[1]$-hardness parameterized by treedepth.
 
The complexity of the two problems differs substantially when considering structural parameters associated with sparse graphs.
While \cw is polynomial-time solvable on trees~\cite{Yannakakis85}, it remains \NP-hard on graphs of bounded pathwidth and hence also on graphs of bounded treewidth~\cite{Monien88}. Thilikos, Serna, and Bodlaender~\cite{Thilikos05_2} showed that \cw can be solved in \XP-time on graphs of bounded treewidth and maximum degree. On the other hand, since \cw is \FPT parameterized by cutwidth, the same holds for pathwidth combined with the maximum degree. 

\im is known to be \NP-complete, even on bipartite graphs of maximum degree six~\cite{BiedlCGHW05}, on planar graphs of maximum degree four, and on $5$-regular graphs~\cite{KaraKW07}.
Lokshtanov, Misra, and Saurabh~\cite{LokshtanovMS13} established
fixed-parameter tractability when parameterized by the combination of treewidth and maximum degree. Their algorithm also implies that \im belongs to \textsf{XP} when parameterized by treewidth alone. Subsequently, Ganian, Kim, and Szeider~\cite{ganian22} generalized this result by proving that \im is \FPT when parameterized by tree-cut width.

Altogether, these results leave several gaps in our understanding of the parameterized complexity of both problems.
In particular, the tractability results for restricted variants of twin cover raise the question of how essential the additional restrictions are. Also, despite the numerous algorithmic results for \im, to the best of our knowledge, no $W[1]$-hardness results have previously been established for any of the structural parameters considered in this work. 
Finally, the previously known algorithms for \cw parameterized by neighborhood diversity and vertex integrity leave open whether the dependence on these parameters can be removed from the exponent of the input size.
A related question concerns the computation of pathwidth itself. Bodlaender and Kloks~\cite{BodlaenderK96} showed that, for every fixed bound on the treewidth of the input graph, its pathwidth can be computed in polynomial time. Whether the exponent can be chosen independently of the treewidth is a long-standing open question that Groenland, Joret, Nadara, and Walczak~\cite{GroenlandJNW23} trace back to 1993.
We address all of these questions in this work.

\subsection{Our Contribution}
For \cw, we improve the \XP algorithms of Jacobsen et al.~\cite{Jacobsen26} and Bakken~\cite{Bakken18} and obtain that \cw is \FPT when parameterized by vertex integrity (\Cref{thm:vi}) and neighborhood diversity (\Cref{thm:nd}).
We also prove $W[1]$-hardness for \cw parameterized by the twin-cover number (\Cref{thm:tc}) and treewidth plus the maximum degree, which even holds on graphs with treewidth at most two (\Cref{thm:twd}). 
Independent to this work, Lee~\cite{Lee2026CutwidthTwinCover} recently established $W[1]$-hardness and a matching \XP algorithm for \cw parameterized by the twin-cover number.

We extend the hardness result of \Cref{thm:twd} to \textsc{Pathwidth} (\Cref{thm:pw-tw}) by proving that this problem is $W[1]$-hard when parameterized by treewidth plus maximum degree.
This negatively answers the long-standing question whether \textsc{Pathwidth} is \FPT when parameterized by treewidth, unless \(\mathsf{FPT}=\mathsf{W[1]}\).

For \im, we answer the open question by Misra and Mittal~\cite{misra20} and establish that the problem is $W[1]$-hard when parameterized by the twin-cover number (\Cref{thm:tcn}).
Additionally, we show $W[1]$-hardness when \im is parameterized by treedepth (\Cref{thm:td}).

\subsection{Structure and Technical Overview}
We start by showing the \(W[1]\)-hardness of \cw and \im parameterized by the twin cover number in \Cref{sec:twin-cover}.
To show this we first introduce an intermediate problem that can be seen as a generalization of \textsc{Partition} which might be of independent interest.
We show that this problem is \(W[1]\)-complete.
The \(W[1]\)-hardness for \cw and \im follows from the same construction only with different threshold values.
In \Cref{sec:imbalance-td} we show that \im is \(W[1]\)-hard parameterized by treedepth.
The reduction also uses our introduced problem.
Next, we show the hardness results for \cw and \textsc{Pathwidth} parameterized by the treewidth plus maximum degree.
For this result we show \(W[1]\)-hardness for a problem closely related to \cw.
Using this intermediate result we show that \cw is \(W[1]\)-hard parameterized by the maximum degree even when the treewidth is two.
Applying another transformation shows the \textsc{Pathwidth} result.

In \Cref{sec:cutwidth-vi,sec:cutwidth-nd} we show that \cw is \FPT when parameterized by vertex integrity and neighborhood diversity respectively.
Both results are obtained in the same fashion: first introducing new structural insights and afterwards using known techniques to solve the instances.

\section{Preliminaries}\label{sec:preliminaries}
For a non-negative integer $x$, we write $[x]=\set{1,\dots,x}$ and $[x]_0 = \set{0,\dots,x}$.
All logarithms are to base~$2$.
We write $A\sqcup B$ for the union of two disjoint sets $A$ and $B$.

All graphs $G=(V,E)$ are finite, simple and undirected, and we assume $\abs{V} \geq 1$.
For $X\subseteq V$, $G[X]$ is the subgraph of $G$ induced by $X$, and $G-X=G[V\setminus X]$.
For a vertex $v$, we write $G-v$ for $G-\set{v}$.
The connected components of a graph \(G\) are denoted by \(\mathrm{cc}(G)\).

We use the notions and definitions of layouts, prefixes, cuts, \cw and \im as defined in the introduction.
In addition, a layout $\sigma$ of $G$ induces the order $<_\sigma$ on $V$, where $u<_\sigma v$ if and only if $u$ precedes $v$ in $\sigma$.
Thus, $N_L(v,\sigma)=\set{u\in N(v)}[u<_\sigma v]$ and $N_R(v,\sigma)=\set{u\in N(v)}[v<_\sigma u]$.
We say that the edges in $E(P,V\setminus P)$ \emph{leave} the set $P\subseteq V$, and we write $P_t$ for $P_t(\sigma)$ when the layout is clear from the context.

We now define the parameters considered in this paper.
\begin{definition}[Twins]\label{def:twins}
    Two distinct vertices $u,w$ of $G$ are \emph{twins} if $N(u)\setminus\set{w}=N(w)\setminus\set{u}$. Adjacent twins are \emph{true twins}; they satisfy $N[u]=N[w]$. Non-adjacent twins are \emph{false twins}; they satisfy $N(u)=N(w)$.
\end{definition}
For vertices $u,v$ of $G$, we write $u\sim v$ if $u=v$ or $u$ and $v$ are twins.
The \emph{twin relation} $\sim$ is an equivalence relation on $V$~\cite[Lemma~1]{Lampis12}.

\begin{definition}[Twin cover]\label{def:tc}
  A set $X\subseteq V$ is a \emph{twin cover} of $G$ if, for every edge $\set{u,w}\in E$, at least one of $u$ and $w$ is in $X$ or $u$ and $w$ are true twins.
  The \emph{twin-cover number} $\tc(G)$ of $G$ is the minimum size of a twin cover of $G$.
\end{definition}
Equivalently, $X$ is a twin cover of $G$ if and only if the vertex set of every connected component of $G-X$ is a clique whose vertices are pairwise true twins in $G$.

\begin{definition}[Neighborhood diversity]\label{def:nd}
  The \emph{neighborhood diversity} $\nd(G)$ of $G$ is the number of equivalence classes of the twin relation of $G$.
\end{definition}

\begin{definition}[Vertex integrity]\label{def:vi}
  The \emph{vertex integrity} of $G$ is
  \[
    \mathrm{vi}(G)=\min_{S\subseteq V}\paren[\Big]{\abs{S}+\max_{C\in\mathrm{cc}(G-S)}\abs{V(C)}}.
  \]
\end{definition}
Thus, $\mathrm{vi}(G)\le k$ if and only if there is a \emph{separator} $S\subseteq V$ such that $\abs{S}+\abs{V(C)}\le k$ for every component $C$ of $G-S$.
The parameter restricts the size of the components of $G-S$, but not their internal structure.

\begin{definition}[Treedepth]\label{def:td}
  The \emph{treedepth} $\mathrm{td}(G)$ of a graph $G=(V,E)$ is defined recursively.
  If $\abs{V}=1$, then $\mathrm{td}(G)=1$.
  If $G$ is connected and $\abs{V}\ge2$, then $\mathrm{td}(G)=1+\min_{v\in V}\mathrm{td}(G-v)$.
  If $G$ is not connected, then $\mathrm{td}(G)=\max_{C\in\mathrm{cc}(G)}\mathrm{td}(C)$.
\end{definition}

\begin{definition}[Treewidth and pathwidth]\label{def:tw}
  A \emph{tree decomposition} of $G$ consists of a tree $\cT$ and a set $X_t\subseteq V$ for every node $t$ of $\cT$, called a \emph{bag}, such that
  \begin{itemize}
    \item for every vertex $v\in V$, the nodes $t$ with $v\in X_t$ induce a non-empty connected subtree of $\cT$, and
    \item for every edge $\set{u,w}\in E$, there is a node $t$ with $u,w\in X_t$.
  \end{itemize}
  Its \emph{width} is the maximum of $\abs{X_t}-1$ over all nodes $t$.
  The \emph{treewidth} $\tw(G)$ is the minimum width of a tree decomposition of $G$.
  A \emph{path decomposition} is a tree decomposition in which $\cT$ is a path; we write it as the sequence $(X_1,\dots,X_r)$ of its bags.
  The \emph{pathwidth} $\pw(G)$ is the minimum width of a path decomposition of $G$.
\end{definition}
The \textsc{Pathwidth} problem asks, given a graph $G$ and an integer $K$, whether $\pw(G)\le K$.

\section{Cutwidth and Imbalance Parameterized by the Twin Cover Number}\label{sec:twin-cover}
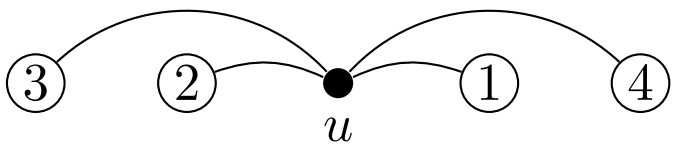
\begin{figure}[tbh]
  \centering
  \begin{tikzpicture}[tcv/.style={circle, fill, inner sep=2pt}, clique/.style={circle, draw, inner sep=1pt}]
    \node[tcv, label=below:{\(u\)}] (u) at (0,0) {};
    \foreach \weight/\x in {3/-2, 2/-1, 1/1, 4/2} {
      \node[clique] (c\weight) at (\x,0) {\weight};
    }
    \draw (c3) edge[bend left=45] (u)
          (c2) edge[bend left=22] (u)
          (c1) edge[bend right=22] (u)
          (c4) edge[bend right=45] (u);
  \end{tikzpicture}
  \caption{Each circle gives the size of a clique.
    The cuts immediately before and after \(u\) have sizes \(3+2\) and \(1+4\), respectively.
    Thus \(u\) has five neighbors on each side and imbalance zero.}
  \label{fig:twin-cover-partition}
\end{figure}

Following Misra and Mittal \cite{misra20}, we call a layout \emph{clean} if every maximal set of true twins appears consecutively.
For each objective there exists a clean optimal layout by Theorems 3 and 6 from \cite{GorznyB19}.
Misra and Mittal use this idea to show that a compactly encoded variant of \textsc{Imbalance} is \NP-hard even when restricted to instances with twin cover number one.
In their reduction from \textsc{Partition}, the encoding specifies a single twin-cover vertex \(u\) and the sizes of the cliques in \(G-u\).
Each item of weight \(w\) gives a clique on \(w\) vertices, all adjacent to \(u\), as illustrated in \Cref{fig:twin-cover-partition}.
Placing each clique entirely to the left or right of \(u\) assigns its item to one of the two parts.

Generalizing this approach to explicitly given graphs has two obstacles.
First, the known \XP algorithm solves \textsc{Imbalance} in polynomial time for constant twin cover number.
Second,  \textsc{Partition} is polynomial-time solvable if the weights in the instance are polynomially bounded in the input length.
We therefore use a generalization of Partition in which one sign assignment must balance several overlapping sets of items.
This problem is \(W[1]\)-hard parameterized by the number of sets even when all weights are encoded in unary.

\subsection{Intermediate Problems}
Ganian, Klute and Ordyniak~\cite[Lemma~3]{GanianKO21} proved that \textsc{Unary Multidimensional Subset Sum} is \(W[1]\)-hard parameterized by the dimension.
In \textsc{Unary Uniform Multidimensional Subset Sum} (\textsc{UUMSS}), each item contributes the same weight in every coordinate in its support, so we can represent it by a single clique.
Dabrowski et al.~\cite[Theorem~32]{DabrowskiJOO26} proved hardness for a related problem on uniform vectors that requires choosing exactly one vector from each prescribed class.

\textsc{Unary Weighted Zero Discrepancy} (\textsc{UWZD}) is \textsc{Multidimensional Partition}~\cite[Section~5]{InamdarLSS23} on uniform vectors.
Viewing each coordinate as a set of items, we seek one bipartition that halves the total weight of every set.
With unit weights this is the zero-discrepancy problem for set systems~\cite{CharikarNN11}.
We prove \(W[1]\)-completeness for \textsc{UUMSS} parameterized by dimension and for \textsc{UWZD} parameterized by the number of sets.

\begin{definition}[\textsc{UUMSS}]
  The input consists of vectors \(a^{(1)}, \ldots, a^{(n)}\in\bZ^d_{\geq 0}\) and a target vector \(t\in\bZ_{\geq 0}^d\), all encoded in unary.
  Each \(a^{(i)}\) is \emph{uniform}, meaning that it has at least one nonzero entry and that all its nonzero entries are equal.
  \textsc{Unary Uniform Multidimensional Subset Sum} (\textsc{UUMSS}) asks whether there is a subset \(S\subseteq [n]\) such that
  \[
    \sum_{i\in S} a^{(i)} = t.
  \]
\end{definition}
\begin{lemma}\label{prop:UUMSS-w1-hard}
  \textsc{UUMSS} is \(W[1]\)-hard when parameterized by the dimension \(d\).
\end{lemma}
\begin{proof}
  We reduce from \textsc{Multicolored Clique}. Let \(G = (V, E)\) be the input graph, with color classes \(V_1,\ldots,V_k\).
  For distinct \(i,j\in[k]\), let \(E_{\set{i, j}}\) be the set of edges between \(V_i\) and \(V_j\). We may discard edges within a color class.
  Fix a bijection \(\mathrm{num}\colon V \to [\abs{V}]\).

  We describe each coordinate of the \textsc{UUMSS} instance by a linear constraint, with one binary variable per item.
  Each item has the same coefficient in every constraint in which it appears, so its vector is uniform.

  For each vertex \(v\in V\) and each edge \(e\in E\), we introduce items of weights \(a_v\) and \(a_e\), with selection variables \(x_v\) and \(x_e\), respectively.
  The constraints select one vertex from each color class and one edge between each pair of color classes.
  Unit items ensure that the endpoints of each selected edge agree with the selected vertices.

  We set
  \[
    a_v \coloneqq 4\abs{V}^3 + \mathrm{num}(v) + (2\abs{V} + 1)(\mathrm{num}(v))^2
    \qquad\text{and}\qquad
    a_e \coloneqq \sum_{v\in e}a_v.
  \]
  We claim that if \(v,u\in V\) and \(e=\set{x,y}\in E\) satisfy \(a_v+a_u=a_e\), then \(\set{v,u}=e\).
  To see this, reduce \(a_v+a_u=a_x+a_y\) modulo \(2\abs{V}+1\). Both sums of vertex numbers lie between \(2\) and \(2\abs{V}\), so
  \[
    \mathrm{num}(v) + \mathrm{num}(u) = \mathrm{num}(x) + \mathrm{num}(y).
  \]
  Substituting this equality into the weight equation gives
  \[
    (\mathrm{num}(v))^2 + (\mathrm{num}(u))^2 = (\mathrm{num}(x))^2 + (\mathrm{num}(y))^2.
  \]
  Squaring the first equality and subtracting the second gives
  \[
    \mathrm{num}(v)\mathrm{num}(u) = \mathrm{num}(x)\mathrm{num}(y).
  \]
  It follows that
  \begin{align*}
    (\mathrm{num}(u) - \mathrm{num}(v))^2
    &= (\mathrm{num}(v))^2 -2\mathrm{num}(v)\mathrm{num}(u) + (\mathrm{num}(u))^2\\
    &= (\mathrm{num}(x))^2 -2\mathrm{num}(x)\mathrm{num}(y) + (\mathrm{num}(y))^2\\
    &= (\mathrm{num}(x) - \mathrm{num}(y))^2.
  \end{align*}
  Taking square roots gives \(\mathrm{num}(v) - \mathrm{num}(u) = \pm(\mathrm{num}(x) - \mathrm{num}(y))\).
  Together with the equality of the sums and the injectivity of \(\mathrm{num}\), this gives \(\set{u, v} = \set{x, y}\).

  Set \(B \coloneqq 7\abs{V}^3 + \abs{V}^2 + \abs{V}\).
  For each \(i\in[k]\), we introduce \(B-1\) unit items with selection variables \(x_{i,1},\ldots,x_{i,B-1}\) and impose the constraint
  \begin{equation}
    \label{eq:vertex-constraint}
    \sum_{v\in V_i}a_vx_v + \sum_{j=1}^{B - 1}x_{i, j} = B.
  \end{equation}
  The unit items contribute at most \(B-1\), so at least one vertex of \(V_i\) must be selected. Since
  \begin{equation}
    \label{eq:only-one-vertex}
    a_v + a_u > 8\abs{V}^3 + 4\abs{V} + 2 > B
  \end{equation}
  for all \(v,u\in V\), at most one vertex of \(V_i\) can be selected.
  For each pair of colors \(\set{i,j}\in\binom{[k]}{2}\), we impose the constraint
  \begin{equation}
    \label{eq:edge-constraint}
    \sum_{e\in E_{\set{i, j}}} a_ex_e + \sum_{\ell=1}^{B - 1}(x_{i, \ell} + x_{j, \ell}) = 2B.
  \end{equation}
  The unit items contribute at most \(2B-2\), and each edge has weight greater than \(B\) by~\eqref{eq:only-one-vertex}. Thus exactly one edge must be selected.
  Let \(v\in V_i\) and \(u\in V_j\) be the selected vertices and let \(e\in E_{\set{i,j}}\) be the selected edge.
  Adding the two vertex constraints~\eqref{eq:vertex-constraint} and subtracting the edge constraint~\eqref{eq:edge-constraint} cancels the shared unit items and gives \(a_v+a_u=a_e\). Hence \(e=\set{u,v}\), so the selected vertices form a multicolored clique.

  Conversely, given a multicolored clique, select its vertex and edge items. For each clique vertex \(v\in V_i\), select \(B-a_v\) of the unit items for color \(i\). This is possible since \(1\leq a_v\leq B\). All vertex constraints then hold, and \(a_{\set{u,v}}=a_u+a_v\) ensures that all edge constraints hold as well.

  The dimension is the number of constraints, \(k+\binom{k}{2}=O(k^2)\).
  There are \(\abs{V}+\abs{E}+k(B-1)=O(k\abs{V}^3)\) items, and all entries of the item and target vectors are \(O(\abs{V}^3)\).
  Thus we can construct the unary instance in polynomial time.
\end{proof}

\begin{definition}[\textsc{UWZD}]
  The input consists of positive integers \(b_1, \ldots, b_n\) encoded in unary and \(r\) subsets \(S_1, \ldots, S_r \subseteq [n]\).
  \textsc{Unary Weighted Zero Discrepancy} (\textsc{UWZD}) asks whether there are signs \(\varepsilon_1,\ldots,\varepsilon_n\in\set{-1,1}\) such that
  \[
    \sum_{i\in S_j} \varepsilon_i b_i = 0
  \]
  for all \(j\in[r]\).
\end{definition}

\begin{lemma}\label{prop:UWZD-w1-hard}
  \textsc{UWZD} is \(W[1]\)-hard when parameterized by the number \(r\) of sets.
\end{lemma}
\begin{proof}
  Let \(a^{(1)}, \ldots, a^{(n)}, t\in\bZ_{\geq0}^d\) be an instance of \textsc{UUMSS}.
  For each item \(a^{(i)}\), let \(b_i\) be the common value of its nonzero entries.
  For each coordinate \(k\in[d]\), start with the set \(S_k=\set{i\in[n]}[a^{(i)}_k\ne 0]\).
  We use the sign \(+1\) to denote a selected item and \(-1\) to denote an unselected item.

  In any solution to \textsc{UUMSS}, the sum of the selected vectors minus the sum of the unselected vectors is \(\overline t=2t-\sum_{i\in[n]}a^{(i)}\).
  The entries of \(\overline t\) may have either sign. We add items whose signed contributions cancel \(\overline t_k\) in each set \(S_k\).

  Introduce two items \(\alpha\) and \(\beta\), each of weight \(R\coloneqq\norm{\overline t}_{\infty}+1\).
  The new set \(\set{\alpha,\beta}\) forces \(\varepsilon_\alpha=-\varepsilon_\beta\).
  For each \(k\in[d]\) with \(\overline t_k\ne 0\), introduce items \(p_k\) and \(q_k\) of weights \(\abs{\overline t_k}\) and \(R-\abs{\overline t_k}\), respectively, and add \(p_k\) to \(S_k\).
  If \(\overline t_k>0\), add the set \(\set{p_k,q_k,\alpha}\). If \(\overline t_k<0\), add \(\set{p_k,q_k,\beta}\).
  The weights of \(p_k\) and \(q_k\) are positive and sum to \(R\), so both items must have the sign opposite to that of the third item in their set.

  Given a solution \(S\) to \textsc{UUMSS}, assign sign \(+1\) to the items in \(S\) and \(-1\) to the remaining original items.
  Set \(\varepsilon_{\alpha}=1\) and \(\varepsilon_{\beta}=-1\). For each \(k\) with \(\overline t_k\ne 0\), give \(p_k\) and \(q_k\) the sign opposite to that of \(\overline t_k\).
  This balances every auxiliary set. In each \(S_k\), the original items contribute \(\overline t_k\), and \(p_k\) cancels this contribution whenever it is nonzero.

  Conversely, suppose the constructed \textsc{UWZD} instance has a solution.
  Reversing all signs preserves zero discrepancy, so we may assume that \(\varepsilon_{\alpha}=1\) and \(\varepsilon_{\beta}=-1\).
  Set \(S \coloneqq \set{i\in[n]}[\varepsilon_i = 1]\).
  In each \(S_k\), the auxiliary contribution is \(-\overline t_k\). If \(\overline t_k=0\), there is no auxiliary item. Otherwise the set containing \(p_k\) and \(q_k\) forces \(\varepsilon_{p_k}\abs{\overline t_k}=-\overline t_k\).
  Hence, for every \(k\in[d]\),
  \begin{align*}
    0
    = \sum_{i\in S_k} \varepsilon_i b_i
    = -\overline t_k + \sum_{i\in S_k\cap[n]} \varepsilon_i b_i
    = -2t_k + \sum_{i\in[n]}a^{(i)}_k + \sum_{i\in[n]} \varepsilon_i a^{(i)}_k
    = -2t_k + \sum_{i\in S}2a^{(i)}_k,
  \end{align*}
  which implies \(\sum_{i\in S}a^{(i)}_k = t_k\).
  Thus \(S\) is a solution to the original \textsc{UUMSS} instance.

  The construction uses at most \(n+2d+2\) items and at most \(2d+1\) sets. All weights are polynomially bounded in the unary input length, so the construction takes polynomial time. The claim now follows from~\Cref{prop:UUMSS-w1-hard}.
\end{proof}

\begin{corollary}
  \textsc{UUMSS} is \(W[1]\)-complete when parameterized by the dimension \(d\).
  \textsc{UWZD} is \(W[1]\)-complete when parameterized by the number \(r\) of sets.
\end{corollary}
\begin{proof}
  Hardness follows from~\Cref{prop:UUMSS-w1-hard,prop:UWZD-w1-hard}. Since the reduction from \textsc{UUMSS} to \textsc{UWZD} uses at most \(2d+1\) sets, it suffices to show membership for \textsc{UWZD}.
  Group the items by their incidence pattern \(T(i)=\{j\in[r]\mid i\in S_j\}\).
  For each occurring pattern \(T\), compute an array \(D_T\) of all signed sums attainable by its items.
  Starting from \(\{0\}\), each item of weight \(b_i\) replaces the current set \(D\) by \(\{s+b_i,s-b_i\mid s\in D\}\).
  All sums lie in \([-B,B]\) for \(B=\sum_{i=1}^n b_i\), so this preprocessing takes polynomial time in the unary input length.

  A nondeterministic RAM guesses an index into each \(D_T\) and accepts if the corresponding entries \(d_T\) satisfy \(\sum_{T\ni j}d_T=0\) for every \(j\in[r]\).
  These sums are precisely the discrepancies of the sets \(S_j\), and the signs realizing the chosen entries can be assigned independently because the groups partition the items.
  There are at most \(2^r\) patterns, so the computation from the first guess onward takes \(O((r+1)2^r)\) RAM steps on polynomially bounded integers.
  Membership follows by the tail-nondeterministic RAM characterization of \(W[1]\)~\cite[Theorem~6.22 and Section~6.4]{FlumG06}.
\end{proof}
\subsection{Construction}\label{sec:twin-cover-construction}
Let \(b_1, \ldots, b_n\) be the weights and \(S_1, \ldots, S_r\subseteq [n]\) the sets of a given UWZD instance.
W.l.o.g.\ every index belongs to at least one set and no set is empty.
Let \(s_i \coloneqq \abs{\set{k\in[r]}[i\in S_k]}\) for every \(i\in[n]\) and \(B \coloneqq \sum_{i\in[n]}s_ib_i\).
We construct a graph \(G\) with \(\tc(G) \leq 2r + 2\).
For each set \(S_k\), construct two vertices \(u_k\) and \(v_k\).
Add two further vertices \(a\) and \(b\).
These \(2r + 2\) vertices will form a twin cover.
Up to reversal, the intended order of these vertices is
\begin{equation}
  \label{eq:twin-cover-order}
  a, u_1, u_2, \ldots, u_r, v_r, v_{r - 1}, \ldots, v_1, b.
\end{equation}
To force this order, between each consecutive pair in~\eqref{eq:twin-cover-order}, add \(Q\coloneqq 5B^5\) paths of length two, each with its own midpoint.

\begin{figure}[tbh]
  \centering
  \begin{tikzpicture}[tcv/.style={circle, fill, inner sep=2pt}, clique/.style={circle, draw, inner sep=1pt}]
    \foreach \t [count=\x from 1] in {a,u_1,u_2,v_2,v_1,b} {
      \node[tcv, label=below:{\(\t\)}] (tcv\x) at (\x, 0) {};
    }
    \foreach \x [remember=\x as \y (initially 1)] in {2,...,6} {
      \draw[thick, dashed, dash expand off] (tcv\y) -- (tcv\x);
    }
    \foreach \c/\n [count=\i from 0] in {2/{2}, 3/{2, 3}, 5/{3}} {
      \node[clique] (c\c) at (-\i, 0) {\c};
      \foreach \nn [evaluate=\nn as \nnn using 7-\nn]in \n {
        \path[draw] (c\c) edge[bend left] (tcv\nn);
        \path[draw] (c\c) edge[bend left] (tcv\nnn);
      }
    }
    \foreach \c/\n [count=\i from 7] in {1/{2, 3}, 4/{2}, 7/{3}} {
      \node[clique] (c\c) at (\i, 0) {\c};
      \foreach \nn [evaluate=\nn as \nnn using 7-\nn]in \n {
        \path[draw] (c\c) edge[bend right] (tcv\nn);
        \path[draw] (c\c) edge[bend right] (tcv\nnn);
      }
    }
  \end{tikzpicture}
  \caption{%
    Construction in \Cref{sec:twin-cover-construction} for the \textsc{UWZD} instance with weights \((1,2,3,4,5,7)\) and index sets \(S_1=\set{1,2,3,4}\) and \(S_2=\set{1,3,5,6}\).
    Each numbered circle represents a clique labeled by its item weight. The weights on each side sum to \(5\) for \(S_1\) and \(8\) for \(S_2\). Each dashed segment represents \(Q\) paths of length two.
    The cutwidth and imbalance of this layout are equal to their respective thresholds.
  }
  \label{fig:cutwidth-w1-hard-construction}
\end{figure}
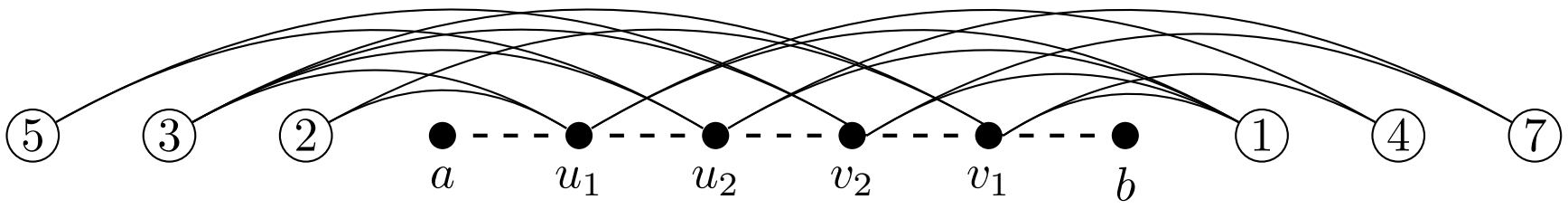

For each weight \(b_i\), construct a clique \(C_i\) of size \((4B+1)b_i\).
For each \(i\in S_k\), connect every vertex of \(C_i\) to both \(u_k\) and \(v_k\).
Removing the vertices in~\eqref{eq:twin-cover-order} leaves the cliques \(C_i\) of true twins and the isolated path midpoints and thus the removed vertices form a twin cover of size \(2r+2\).
\Cref{fig:cutwidth-w1-hard-construction} illustrates the construction.

\subsection{W[1]-Hardness of \cw Parameterized by the Twin Cover Number}
\begin{restatable}{theorem}{thmtc}\label{thm:tc}
  \cw is \(W[1]\)-hard when parameterized by the twin-cover number.
\end{restatable}
\begin{proof}
  Set the target cutwidth to \(T=Q+B(4B+1)\).

  First, suppose that \(\varepsilon_1,\ldots,\varepsilon_n\) is a solution to the \textsc{UWZD} instance.
  Place the twin-cover vertices in the order~\eqref{eq:twin-cover-order} and each path midpoint between its endpoints.
  Place \(C_i\) to the left of \(a\) if \(\varepsilon_i=1\) and to the right of \(b\) if \(\varepsilon_i=-1\). Keep each clique consecutive and order the cliques on each side arbitrarily.

  A cut to the left of \(a\) or to the right of \(b\) splits at most one clique.
  That clique contributes at most \(((4B+1)B)^2=O(B^4)\) internal edges, and there are only \(2B(4B+1)=O(B^2)\) edges between the cliques and the twin cover.
  For sufficiently large \(B\), every exterior cut has size at most \(T\).
  Instances with bounded \(B\) can be solved in polynomial time as \(n \leq B\).

  The cut immediately to the left of \(a\) consists of the edges from the cliques with \(\varepsilon_i=1\) to the twin cover.
  Summing the zero-discrepancy conditions over all sets gives
  \begin{align*}
    \sum_{\substack{i\in[n]\\\varepsilon_i = 1}}\abs{\set{k\in[r]}[i\in S_k]}b_i
    = \frac{B}{2}
    = \sum_{\substack{i\in[n]\\\varepsilon_i = -1}}\abs{\set{k\in[r]}[i\in S_k]}b_i.
  \end{align*}
  Thus the cut immediately to the left of \(a\) has size \(B(4B+1)\), since each set has two twin-cover vertices and the clique sizes are scaled by \(4B+1\).
  Moving the cut past \(a\) adds \(Q\) path edges and brings its size to \(Q+B(4B+1)=T\).
  At each path midpoint, one edge leaves the cut and another enters it. At \(u_k\) or \(v_k\), the number of crossing path edges stays at \(Q\), and the edges to cliques on the left are replaced by equally many edges to cliques on the right because \(S_k\) has zero discrepancy.
  Every cut between \(a\) and \(b\) therefore has size \(T\). Immediately after \(b\), the cut size drops to \(B(4B+1)\).

  Conversely, suppose that the constructed graph has cutwidth at most \(T\).
  By~\cite[Theorem 6]{GorznyB19}, there is an optimal layout in which each class of true twins appears consecutively. Fix such a layout.
  Unless the twin-cover vertices appear in the order~\eqref{eq:twin-cover-order} or its reverse, some cut separates the endpoints of at least two consecutive pairs in that order. Such a cut has size at least \(2Q>T\) for \(B>1\). Reversing the layout if necessary, we may therefore assume the order~\eqref{eq:twin-cover-order}.
  Every clique \(C_i\) has at least \(4B+1\) vertices, so a cut through its middle crosses at least \(\floor{\frac{4B+1}{2}}\cdot\ceil{\frac{4B+1}{2}}=4B^2+2B\) internal edges.
  If \(C_i\) lay between two twin-cover vertices, this cut would also cross at least \(Q\) path edges, giving a cut of size at least \(Q+4B^2+2B>T\).
  Thus every clique \(C_i\) lies either to the left of \(a\) or to the right of \(b\).
  Set \(\varepsilon_i=1\) in the first case and \(\varepsilon_i=-1\) in the second.

  Each cut between \(u_r\) and \(v_r\) separates \(u_k\) from \(v_k\) for every \(k\). For each \(i\in S_k\), every vertex of \(C_i\) therefore contributes exactly one crossing edge to the pair \(u_k,v_k\), whichever side contains \(C_i\).
  The cliques contribute \(B(4B+1)=T-Q\) edges in total. Every cut between \(a\) and \(b\) also crosses at least \(Q\) path edges, so this is the largest possible contribution from the cliques.
  Moving the cut from just after \(u_r\) to just before it removes the edges to cliques on the right with \(i\in S_r\) and adds the edges to cliques on the left with \(i\in S_r\). The contribution from the cliques cannot increase, so
  \[
    \sum_{\substack{i\in S_r\\ \varepsilon_i = 1}} (4B + 1)b_i
    \leq \sum_{\substack{i\in S_r\\ \varepsilon_i = -1}} (4B + 1)b_i.
  \]
  Moving the cut from just before \(v_r\) to just after it gives the reverse inequality. Together these inequalities yield
  \[
    \sum_{i\in S_r}\varepsilon_i b_i = 0.
  \]

  Since \(S_r\) has zero discrepancy, moving past \(u_r\) to the left or past \(v_r\) to the right preserves the contribution \(T-Q\) from the cliques.
  This contribution also stays constant across path midpoints.
  Repeating the argument at \(u_k\) and \(v_k\) for \(k=r-1,\ldots,1\) gives zero discrepancy for every set.
  The vertices \(a\) and \(b\) ensure that the cuts just before \(u_1\) and just after \(v_1\) still cross at least \(Q\) path edges in the final step.

  Since the weights in the \textsc{UWZD} instance are encoded in unary, the graph can be constructed in polynomial time.
  Its twin-cover number is at most \(2r+2\).
  The claimed hardness follows from~\Cref{prop:UWZD-w1-hard}.
\end{proof}

\subsection{W[1]-Hardness of Imbalance Parameterized by the Twin Cover Number}
\begin{restatable}{theorem}{thmtcn}\label{thm:tcn}
  \im is \(W[1]\)-hard when parameterized by the twin-cover number.
\end{restatable}
\begin{proof}
   Set the following threshold
  \[
    T = 2Q + \sum_{i\in[n]}\paren[\Big]{\floor[\Big]{\frac{\abs{C_i}^2}{2}} + 2s_i^2}.
  \]
  In both directions of the proof we consider only clean layouts, in which each \(C_i\) appears consecutively.
  We first compute the contribution of a clique to the total imbalance in a clean layout.
  Let \(i\in[n]\) and further let \(d\) be the absolute difference between the number of twin cover vertices connected to \(C_i\) on the left and the right.
  \(d\) is always even in \(G\) since every clique is connected to an even number of twin cover vertices.
  \(C_i\) contributes \(\floor[\big]{\frac{\abs{C_i}^2}{2}} + 2(\frac{d}{2})^2\) to the total imbalance by Lemma 7 and the equation above in \cite{misra20} as every clique has more vertices than the number of twin cover vertices by definition.

  Let \(\varepsilon_1, \ldots, \varepsilon_n\in\set{-1, 1}\) be a solution for the given UWZD instance.
  We construct a layout with imbalance at most \(T\).
  Place the twin cover vertices in the order depicted in \labelcref{eq:twin-cover-order} and place each two-path midpoint between its endpoints.
  Then place all cliques \(C_i\) with \(\varepsilon_i = 1\) to the left of \(a\) and all cliques with \(\varepsilon_i = -1\) to the right of \(b\).
  All two-path midpoints and all vertices \(u_k, v_k\) have imbalance zero.
  \(a\) and \(b\) both have imbalance \(Q\) and all \(C_i\) have imbalance \(\floor{\frac{\abs{C_i}^2}{2}} + 2s_i^2\) and thus the total imbalance is \(T\).

  For the other direction suppose we have a clean layout with imbalance at most \(T\).
  First note that we can assume that all midpoints of the two-paths are between their endpoints as they can be moved there such that the layout remains clean and without increasing the imbalance:  The imbalance of the midpoint is reduced from two to zero and the imbalance of the crossed endpoint increases by at most two.
  Now \(a\) and \(b\) both contribute \(Q\) to the total imbalance.
  Suppose that the twin cover vertices are not in the order given by \labelcref{eq:twin-cover-order} (or its reverse), then there is a twin cover vertex such that both of the twin cover vertices that are next to it in \labelcref{eq:twin-cover-order} are on the same side of it.
  All \(2Q\) incident two-path midpoints then lie on that side.
  The vertex has at most \(B(4B+1)\) clique neighbors, so its imbalance is at least \(2Q-B(4B+1)\).
  Together with \(a\) and \(b\), these three vertices contribute at least \(4Q-B(4B+1)\), which exceeds \(T\) for sufficiently large \(B\) because \(T-2Q=O(B^4)\) and \(Q=5B^5\) as in the proof of \Cref{thm:tc}.
  We assume that we have a layout with \(a\) on the left and \(b\) on the right which can be achieved by reversing the entire layout.
  Call this layout \(\sigma^{*}\).

  Consider a clique \(C_i\) between the vertices \(a\) and \(b\).
  We show that we can move \(C_i\) outside of the twin cover without increasing the imbalance.
  If \(C_i\) is left of \(v_r\) we move \(C_i\) to the left until it is to the left of \(a\).
  Otherwise we move it to the right of \(b\).
  For a layout \(\sigma\) we define
  \begin{equation*}
    F(\sigma) \coloneqq 2Q + \sum_{i\in[n]}\cI_{\sigma}(C_i) + \sum_{k\in[r]} \paren[\big]{\paren{\abs{N_R(u_k, \sigma)} - \abs{N_L(u_k, \sigma)}} + \paren{\abs{N_L(v_k, \sigma)} - \abs{N_R(v_k, \sigma)}}}
  \end{equation*}
  where \(\cI_{\sigma}(C_i)\) is the imbalance contributed by the vertices of \(C_i\).
  The first \(2Q\) is the contribution of \(a\) and \(b\) to the imbalance, the first sum is the contribution of all cliques, and the last sum is a signed variation of the imbalance of the remaining twin cover vertices.
  We have \(F(\sigma^{*}) \leq \cI(\sigma^{*}) \leq T\).
  We use \(F\) to track changes while moving the cliques outwards.

  When \(C_i\) is moved directly to the left of a neighboring vertex the imbalance of the layout may change.
  Let \(u_k\) be the neighboring vertex.
  We analyze how the value of \(F\) changes.
  Only the parts concerning \(C_i\) and \(u_k\) can change.
  The term \(\paren{\abs{N_R(u_k, \sigma)} - \abs{N_L(u_k, \sigma)}}\) is reduced by \(2\abs{C_i}\).
  Let \(d\) be the absolute difference of the number of neighboring twin cover vertices to the left and to the right of \(C_i\) before the move to the left of \(u_k\).
  The imbalance of \(C_i\) is changed from \(\floor{\frac{\abs{C_i}^2}{2}} + 2(\frac{d}{2})^2\) to \(\floor{\frac{\abs{C_i}^2}{2}} + 2(\frac{d + 2}{2})^2\).
  Since \(d + 2 \leq 2s_i\) the contribution of \(C_i\) is increased by
  \[
    2\paren[\Big]{\frac{d + 2}{2}}^2 - 2\paren[\Big]{\frac{d}{2}}^2 = 2d + 2 < 4s_i < 4B + 1 \leq \abs{C_i}.
  \]
  In total the value of \(F\) strictly decreases.
  A symmetrical argument shows the same fact when a clique is moved to the right.

  After all cliques are moved outside of the twin cover we obtain the layout \(\sigma'\).
  We have that \(F(\sigma')=T\) since all summands of the last sum are zero as the signed sums cancel out for every \(k\in[r]\).
  Thus \(T = F(\sigma') \leq F(\sigma^{*}) \leq \cI(\sigma^{*}) \leq T\).
  No clique was moved over a neighboring vertex as this would strictly decrease the value \(F\).
  Thus the imbalance never changed and the imbalance of the resulting layout is also bounded by \(T\).
  In fact it is exactly \(T\), since \(a\) and \(b\) contribute \(2Q\) together and the remaining imbalance is contributed by the cliques as they are outside of the twin cover.
  In particular this means all \(u_k, v_k\) have imbalance zero.
  Set \(\varepsilon_i = 1\) if \(C_i\) lies to the left of \(a\), and set \(\varepsilon_i = -1\) otherwise.
  This gives a zero discrepancy partition for every \(S_k\) since all \(u_k, v_k\) have imbalance zero.

  In conclusion we have constructed a parameterized reduction and the \(W[1]\)-hardness of \textsc{Imbalance} parameterized by twin cover follows from \Cref{prop:UWZD-w1-hard}.
\end{proof}

\section{Imbalance Parameterized by Treedepth}\label{sec:imbalance-td}
In this section, we show the following theorem:
\begin{theorem}\label{thm:td}
  \im is \(W[1]\)-hard when parameterized by treedepth, even on bipartite 2-degenerate graphs.
\end{theorem}
The construction is conceptually similar to the one in \Cref{sec:twin-cover-construction}.
To obtain a bound on treedepth, we replace the cliques by weighted edges.
We replace each edge of weight \(w\) by \(w\) paths of length two, using a fresh midpoint for each.
Since the weights are polynomially bounded, the resulting graph has polynomial size.

\begin{proof}
  Let \(b_1, \ldots, b_n\) be the weights and \(S_1, \ldots, S_r\subseteq [n]\) the sets of a given UWZD instance.
  W.l.o.g.\ every item belongs to at least one set and no set is empty.
  Again, let \(s_i \coloneqq \abs{\set{k\in[r]}[i\in S_k]}\).

  For every set \(S_k\) we introduce a vertex \(u_k\).
  For every \(i\in[n]\) we introduce two vertices \(v_i\) and \(a_i\) and connect them with \(s_ib_i + 1\) two-paths with unique midpoints.
  We join \(u_k\) and \(v_i\) with \(b_i\) two-paths if and only if \(i\in S_k\).
  Let \(G\) be the constructed graph.
  To bound the treedepth, consider the following elimination order.
  Deleting all \(u_k\) leaves one connected component for every \(i\in[n]\).
  Within every component, removing \(v_i\) and \(a_i\) leaves only isolated midpoints.
  Hence \(\mathrm{td}(G) \le r + 3\).
  \(G\) is bipartite and 2-degenerate since all connections in \(G\) are implemented with two-paths.
  We set \(T \coloneqq \sum_{i\in[n]}\paren{s_ib_i + 2}\) as the threshold.

  Let \(\varepsilon_1, \ldots, \varepsilon_n\in\set{-1, 1}\) be a solution to the UWZD instance.
  We construct an ordering as follows.
  Place the vertices in five consecutive groups, in this order: the \(a_i\) with \(\varepsilon_i=1\), the \(v_i\) with \(\varepsilon_i=1\), all \(u_k\), the \(v_i\) with \(\varepsilon_i=-1\), and the remaining \(a_i\).
  Then insert each midpoint between its endpoints.
  Every \(a_i\) has imbalance \(s_ib_i + 1\) and every \(v_i\) has imbalance \(1\).
  Each \(u_k\) has imbalance zero because \(S_k\) has zero discrepancy.
  The midpoints have imbalance zero as they are between their endpoints.
  In total the imbalance is exactly \(T\).

  In the other direction, assume we have a layout with imbalance at most \(T\).
  As in the proof of \Cref{thm:tcn}, we can assume that all midpoints of the two-paths lie between their endpoints.
  Every \(a_i\) contributes \(s_ib_i + 1\) to the total imbalance.
  The minimum possible imbalance contributed by \(v_i\) is 1 since \(v_i\) and \(a_i\) are connected with \(s_ib_i + 1\) two-paths.
  This minimum is attained only when all connected \(u_k\) are placed on one side of \(v_i\) and \(a_i\) on the other.
  By the definition of the threshold this means every \(v_i\) contributes exactly 1 to the imbalance and all its connected \(u_k\) have to be on one side of \(v_i\) and \(a_i\) on the other.
  This implies that the \(u_k\) have imbalance zero.
  Set \(\varepsilon_i = 1\) if \(v_i\) is on the left of all its connected \(u_k\) and \(\varepsilon_i = -1\) otherwise.
  For each \(k\), the number of neighbors to the left of \(u_k\) minus the number to its right is \(\sum_{i\in S_k}\varepsilon_i b_i\).
  Since each \(u_k\) has imbalance zero, the \(\varepsilon_i\) are a solution to the original UWZD instance.

  Since the weights are encoded in unary, the construction takes polynomial time.
  Together with the bound \(\mathrm{td}(G)\le r+3\), this gives a parameterized reduction.
  The claimed hardness follows from \Cref{prop:UWZD-w1-hard}.
\end{proof}

\section{Cutwidth and Pathwidth Parameterized by Treewidth and Maximum Degree}
\label{sec:cw-pw-treewidth-degree}

Thilikos, Serna, and Bodlaender~\cite{Thilikos05_2} gave an \(\XP\)
algorithm for \cw parameterized by treewidth and maximum degree. We
prove hardness already at treewidth two. Our starting point is
\textsc{Set Packing} on a small universe. Each of \(k\) trees chooses
one set, and leaf budgets test whether two chosen sets contain the
same element. We then replace each budget by a tree of prescribed
cutwidth. An exact reduction from \cw to \textsc{Pathwidth} gives the
second result.

\subsection{Intermediate Problem}

In an edge-weighted graph, cut size is the total weight of the crossing
edges. The \emph{weighted degree} of a vertex is the total weight of
its incident edges. An edge \emph{passes over} \(v\) in a layout
\(\sigma\) if its endpoints lie strictly on opposite sides of \(v\).
Write \(\load_\sigma(v)\) for the total weight of the edges passing
over \(v\).

\begin{definition}[\textsc{Tree Layout with Leaf Budgets}]
  The input is a tree \(T\) with positive integer edge weights, a set
  \(M\) of marked leaves, and a nonnegative integer budget \(b(v)\)
  for each \(v\in M\). The question is whether \(T\) has a layout
  \(\sigma\) with \(\load_\sigma(v)\le b(v)\) for all \(v\in M\).
\end{definition}

Let \(N=|V(T)|\), let \(d\) be the maximum weighted degree, and put
\[
  B=\max\bigl(\{0\}\cup\{b(v):v\in M\}\bigr),\qquad
  L=1+\lceil\log_2 N\rceil,\qquad
  D=\max\{1,d,\lceil B/L\rceil\}.
\]
The ratio \(B/L\) matters because replacing a budget will use a tree
whose size is exponential in the prescribed cutwidth divided by \(D\).

\begin{lemma}\label{lem:packing-budgets}
  \textsc{Tree Layout with Leaf Budgets} is \(W[1]\)-hard
  parameterized by \(D\), even when all weights belong to
  \(\{1,2,3\}\) and the maximum weighted degree is at most \(12\).
\end{lemma}

We reduce from \textsc{Set Packing}. Given a family \(\mathcal F\) of
\(m\) sets over a universe \(U\), the task is to find \(k\) pairwise
disjoint members. By Gadekar~\cite[Theorem~1]{Gadekar24}, the problem
is \(W[1]\)-hard parameterized by \(k\) even if
\(|U|=O(k\log m)\). We may assume \(2\le k\le m\). If the family
contains the empty set, replace it by a singleton on a fresh element.
This preserves all disjointness relations between distinct members
and lets us detect a repeated choice by a shared element.

\subsection{Construction}\label{sec:leaf-budget-construction}

Put \(H=\lceil\log_3 m\rceil\). For each \(i\in[k]\), take a complete
rooted ternary tree \(T_i\) of height \(H\). Label its depth-\(H\)
vertices, called \emph{terminals}, with the members of \(\mathcal F\),
using every member at least once. Join each root to the \(i\)-th
vertex of a new path on \(k\) vertices. Every edge so far has weight
\(3\). A choice of one terminal in each tree represents \(k\) sets.

The first \(k\) stages of the construction each belong to one tree.
At each terminal of \(T_i\), attach two marked leaves of incident
weight \(3\), called \emph{guards}. Put \(P_i=3(i-1)(H+1)\) and give
both guards budget \(P_i+3H\).

\begin{figure}[htbp]
  \centering
  \begin{tikzpicture}[font=\footnotesize,
      marked/.style={vtx,fill=black},
      terminal/.style={vtx,double,double distance=1pt}]
    \foreach \i/\x in {1/0,2/1.65,3/3.3} {
      \node[vtx] (p\i) at (\x,0.8) {};
      \node[vtx,label=right:{$T_\i$}] (r\i) at (\x,0.12) {};
      \draw (p\i) -- (r\i);
      \foreach \j/\dx in {1/-0.54,2/0,3/0.54} {
        \node[vtx] (t\i\j) at (\x+\dx,-0.65) {};
        \draw (r\i) -- (t\i\j);
      }
    }
    \draw (p1) -- (p2) -- (p3);
    \node[terminal,label=below:{$F$}] at (t22) {};
    \node at (1.65,1.35) {(a) The three selection trees};

    \begin{scope}[xshift=5.45cm]
      \node[terminal,label=left:{$F$}] (terminal) at (0,0) {};
      \node[vtx] (s) at (2,0) {};
      \node[vtx] (t) at (4,0) {};
      \draw (terminal) -- (s) -- (t) -- (4.6,0);
      \node[anchor=west,inner sep=0pt] at (4.65,0) {$\cdots$};
      \foreach \parent/\x/\w/\name/\budget in
        {terminal/0/3/{guards}/9,s/2/2/{test \(s\)}/A_s,t/4/1/{test \(t\)}/{A_t+2}} {
        \foreach \y in {0.64,-0.64} {
          \node[marked] (mark) at (\x,\y) {};
          \draw (\parent) -- node[right,inner sep=2pt] {$\w$} (mark);
        }
        \node at (\x,0.98) {\name};
        \node at (\x,-1.00) {$b=\budget$};
      }
      \node at (2,1.35) {(b) Attachments at the terminal labelled \(F\)};
    \end{scope}
  \end{tikzpicture}
  \caption{The construction for \(k=3\) and \(H=1\). Each terminal has
    attachments as shown for the circled terminal of \(T_2\). Its first two
    tests are \(s=(u,1,2)\) and \(t=(v,2,3)\), where \(u\in F\) and
    \(v\notin F\). Filled vertices are marked leaves. The budget below each
    pair applies to both leaves, and unlabelled edges have weight \(3\).}
  \label{fig:leaf-budget-tree}
\end{figure}
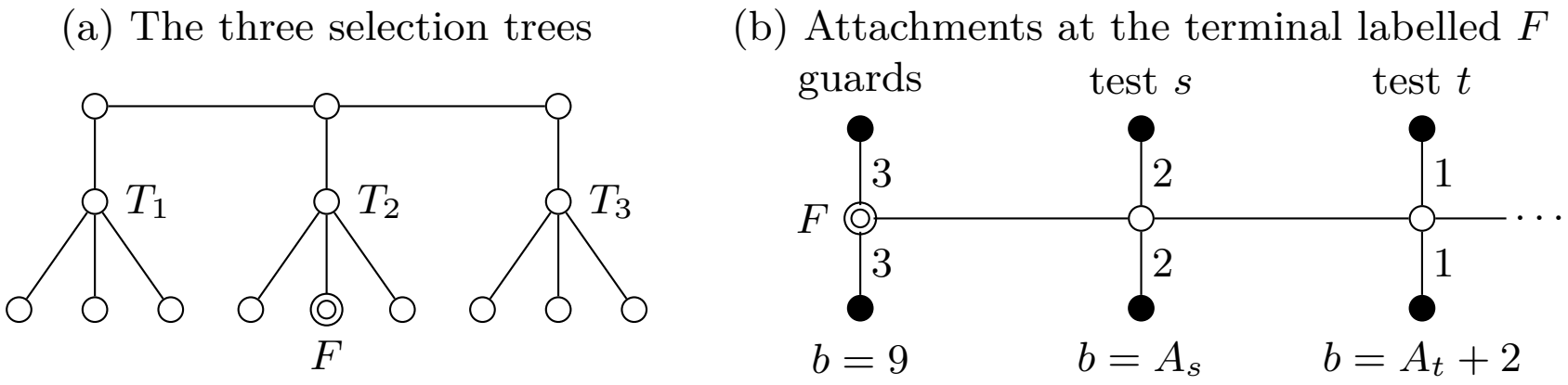

Next, fix an order on the \(q=\binom{k}{2}|U|\) triples
\((u,i,j)\) with \(u\in U\) and \(1\le i<j\le k\). Test \(s\) is
the \(s\)-th triple and has base
\[
                     A_s=3k(H+1)+3(s-1).
\]
At each terminal of \(T_i\), append a path with one vertex for each
test involving \(i\), in test order. Its edges, including the edge to
the terminal, have weight \(3\). For test \(s\) with triple \((u,i,j)\), attach two
marked leaves to its path vertex at each participating terminal. Each
leaf has incident weight \(w=1\) in \(T_i\) and \(w=2\) in \(T_j\).
At a terminal labelled \(F\), its budget is
\[
     b=\begin{cases}
            A_s,       & u\in F,\\
            A_s+3-w,   & u\notin F.
        \end{cases}
\]
Thus, if \(u\in F\), a leaf can accommodate only the load from
preceding stages. Otherwise it can also accommodate the edge from
the other participating tree. \Cref{fig:leaf-budget-tree} illustrates
the attachments at one terminal.

\begin{proof}[Proof of \Cref{lem:packing-budgets}]
  First suppose that \(F_1,\ldots,F_k\) are pairwise disjoint.
  Choose a terminal labelled \(F_i\) in \(T_i\). Let \(S\) consist
  of the connecting path, the paths from its vertices to the chosen
  terminals, and the paths appended to those terminals. Place the vertices
  of \(S\) in arbitrary order in one consecutive central block. Since every
  marked leaf lies outside this block, its load is independent of the order
  within \(S\). Fill both sides of the block from the outside in.

  At stage \(i\), follow the chosen path in \(T_i\) from root to terminal.
  At each of its \(H\) branchings, place one of the two unchosen child
  subtrees entirely to the left of \(S\) and the other entirely to the
  right. Each subtree forms a consecutive block with all its attached
  vertices. Then place one chosen guard
  on each side. At either guard, each earlier tree contributes
  \(3(H+1)\), from \(H\) sibling edges and one guard edge. The current
  tree contributes \(H\) sibling edges of weight \(3\), giving load
  \(P_i+3H\).

  At test \(s\) with triple \((u,i,j)\), put one leaf of each chosen pair on each side.
  If a chosen set contains \(u\), put its leaf first on both sides.
  Disjointness leaves at most one such set. The first leaf sees load
  \(A_s\). The second sees \(A_s\) plus the weight of the first leaf,
  which equals \(3-w\) for the second leaf of weight \(w\).
  \Cref{fig:disjointness-test} shows the order when \(u\in F_i\).
  Each side contributes another three units to later tests.

\begin{figure}[htbp]
  \centering
  \begin{tikzpicture}[font=\footnotesize, marked/.style={vtx,fill=black}]
    \draw[rounded corners=2pt,fill=CatBlue!8] (4.0,-0.27) rectangle (6.2,0.27);
    \node at (5.1,0) {\(S\)};
    \node[vtx] (ti) at (4.45,0) {};
    \node[vtx] (tj) at (5.75,0) {};
    \foreach \side/\xi/\xj in {left/0/1.85,right/10.2/8.35} {
      \node[marked] (i-\side) at (\xi,0) {};
      \node[marked] (j-\side) at (\xj,0) {};
      \node[below=4pt] at (i-\side) {\(A_s\)};
      \node[above=4pt] at (j-\side) {\(A_s+1\)};
    }
    \draw (i-left) to[out=38,in=142] node[midway,above] {\(1\)} (ti)
      to[out=38,in=142] node[midway,above] {\(1\)} (i-right);
    \draw[thick] (j-left) to[out=-32,in=-148] node[midway,below] {\(2\)} (tj)
      to[out=-32,in=-148] node[midway,below] {\(2\)} (j-right);
  \end{tikzpicture}
  \caption{A test \(s=(u,i,j)\) with \(u\in F_i\) and \(u\notin F_j\).
    Each marked leaf is labelled with its load. On each side of the block
    \(S\), the weight-\(1\) edge from the outer leaf of \(T_i\) passes over
    the inner leaf of \(T_j\), raising its load to its budget of \(A_s+1\).
    If \(F_j\) also contained \(u\), the inner leaf would exceed its budget
    in either order.}
  \label{fig:disjointness-test}
\end{figure}
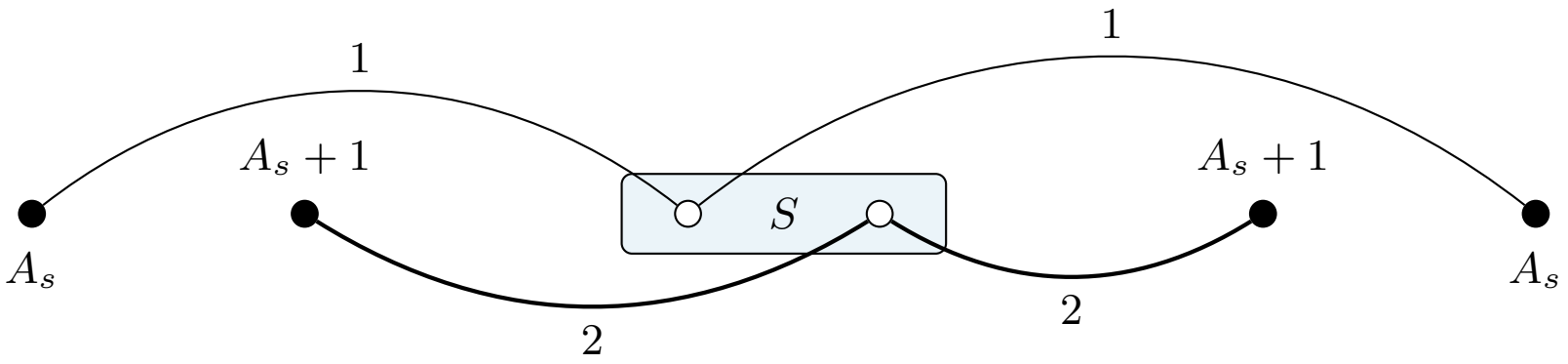

  It remains to order the blocks that contain unchosen terminals.
  For a block with its parent to the right, place two child blocks,
  then their parent vertex, then the third child block. Apply the
  rule recursively, reflecting it whenever the external parent lies
  to the left. Inside any one child block, at most one edge of weight
  \(3\) passes over the block in addition to its own link to its
  parent. For the second child this is the link from the first child.
  For the third child it is the link to the external parent.

  At a terminal with its parent to the right, put one guard first,
  traverse the appended path from its tip towards the terminal, then
  put the terminal and its other guard. At each path vertex put one
  of its two test leaves immediately before it and the other
  immediately after it. Reflect the order if the parent is to the
  left.

  Suppose the unchosen subtree starts at depth \(h\). The edges passing
  over the entire terminal block contribute the same load at every guard
  and test leaf in it. The outer stages contribute \(P_i+3(h-1)\), and
  the recursion adds at most \(3(H-h)\), so this common load is at most
  \(P_i+3H-3\).

  The guard farther from the parent sees only this common load. The guard
  nearer the parent lies between the terminal and its parent, so their
  edge adds exactly \(3\) at that guard. Its load is thus at most
  \(P_i+3H\), with equality at the last branching (\(h=H\)).
  Every test leaf lies between the farther guard and the terminal, so
  their edge adds \(3\) at the test leaf. Since the appended path is
  laid out in path order and each test leaf is next to its path vertex,
  at most one path edge contributes a further \(3\). Thus every test
  leaf in the block has load at most \((P_i+3H-3)+6=P_i+3(H+1)\le A_1\).
  This verifies every budget.

  Conversely, fix a layout respecting the budgets. In each \(T_i\),
  start at the root and examine the three child subtrees. Among their
  vertices, including all attachments except the test leaves, find
  the first and last in the layout. Choose a child containing
  neither, and repeat until reaching a terminal. Define \(S\) from
  these choices as above, and let \(I\) be the layout interval
  spanned by \(S\). At each branching let \(Q\) be the tree path
  between the two extrema just used. Its endpoints strictly enclose
  both guards of the chosen terminal. Its edges have weight \(3\)
  and lie in the two unchosen subtrees or their links to the
  branching vertex. Consequently the \(H\) paths from each tree
  are pairwise edge-disjoint, also across trees, and avoid the edges
  of \(S\) and all chosen leaf edges. If their endpoints enclose a
  chosen leaf, each such path has an edge passing over that leaf.

  We process the stages in order. Initially the whole layout is
  available and the base load is zero. After each stage we retain
  an interval strictly containing \(I\). Its boundary leaves have
  their budgets exhausted by edges already counted. Any later
  chosen leaf must lie strictly inside this interval, since its
  edge to \(S\) would otherwise pass over a boundary leaf. Inside
  the interval, the counted edges contribute at least the new base
  at every later chosen leaf. We verify these assertions together.

  At stage \(i\), the preceding base is \(P_i\). Each of the \(H\)
  paths for \(T_i\) contributes another \(3\) at either chosen guard.
  A guard inside \(I\) would also have an edge of the connected tree
  \(S\) passing over it, exceeding its budget. If both guards lay
  on the same side of \(I\), the inner guard would also see the
  outer guard's edge. Thus there is one guard on each side. Both
  attain their budget. Retain the interval between them. The \(H\)
  paths enclose this interval, and at every later leaf in it one of
  the two guard edges passes over the leaf, since their common
  neighbour lies in \(S\). The new base is \(P_i+3(H+1)\).

  At test \(s\) with triple \((u,i,j)\), the preceding base is \(A_s\). A current
  leaf inside \(I\) would see an additional edge of \(S\) of weight
  \(3\), whereas its budget is at most \(A_s+2\). On either
  nonempty side of \(I\), let \(z\) be the current leaf nearest
  \(I\), and let \(a\) be the total weight of the current leaves on
  that side. All their edges except the edge of \(z\) pass over
  \(z\), so
  \[
                    A_s+a-w(z)\le b(z)\le A_s+3-w(z).
  \]
  Thus each side receives at most three units. The four weights are
  \(1,1,2,2\), so each side receives one leaf of each weight. If
  both selected sets contained \(u\), both leaves on a side would
  have budget \(A_s\), and the inner one would exceed it. Hence this
  test succeeds. Retain the interval between the two innermost
  current leaves on opposite sides. The displayed inequalities are
  equalities there, so their budgets are exhausted. Each pair now
  straddles \(I\) and shares a neighbour in \(S\), so together the
  pairs contribute three units at every later leaf in the retained
  interval. This gives the next base \(A_s+3\) and proves the
  induction.

  All tests refer to the same \(k\) terminals. Their nonempty labels
  are therefore distinct and pairwise disjoint. There are fewer
  than \(3m\) terminals per tree, and the construction takes
  polynomial time and has \(N=O(m(k+q))\) vertices. Each branching
  vertex and each terminal has weighted degree at most \(12\), and
  all other vertices have weighted degree at most \(12\) as well.
  Finally \(N\ge m\) and
  \[
          B\le 3k(H+1)+3q=O(k^3\log m).
  \]
  Thus \(D=O(k^3)\), as required.
\end{proof}

The equivalence also holds for unrestricted \textsc{Set Packing}.
The logarithmic bound on \(|U|\) was used only to bound \(D\).
In particular, parameterizing the budget problem by maximum
weighted degree alone already gives \(\NP\)-hardness at degree \(12\).

\subsection{W[1]-Hardness of \cw Parameterized by Treewidth and Maximum Degree}

To enforce the budget at a leaf \(v\), we attach a tree that uses
exactly \(K-b(v)\) units of cutwidth. The following construction gives
an attachment point at an end of an optimal layout.

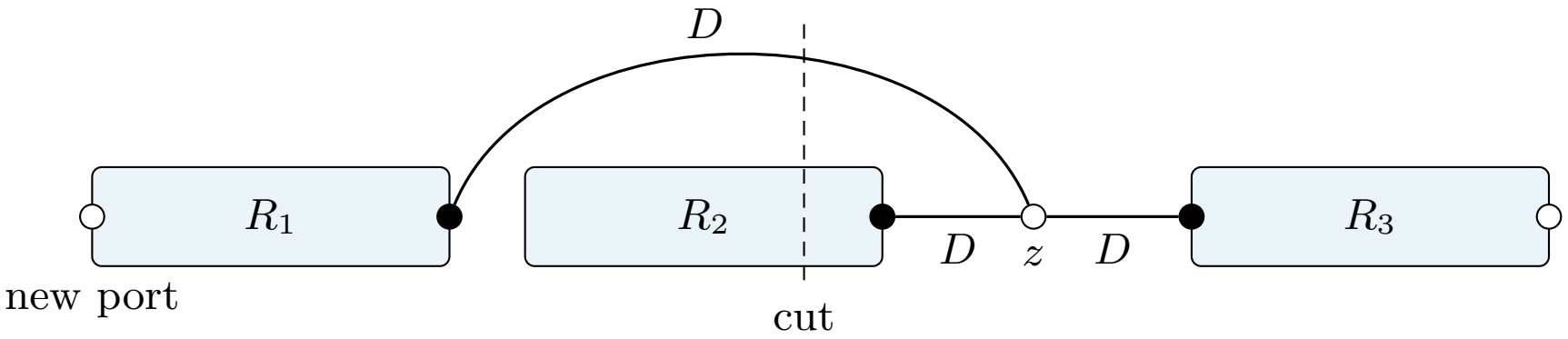
\begin{figure}[tbp]
  \centering
  \begin{tikzpicture}[font=\small,
      copy port/.style={vtx,fill=black},
      joining edge/.style={semithick}]
    \foreach \i/\x in {1/0,2/3.15,3/8.0} {
      \draw[rounded corners=2pt,fill=CatBlue!8]
        (\x,-0.36) rectangle (\x+2.6,0.36);
      \node at (\x+1.3,0) {$R_\i$};
    }
    \node[vtx] at (0,0) {};
    \node[below] at (0,-0.36) {new port};
    \node[copy port] (p1) at (2.6,0) {};
    \node[copy port] (p2) at (5.75,0) {};
    \node[vtx,label=below:{$z$}] (z) at (6.85,0) {};
    \node[copy port] (p3) at (8.0,0) {};
    \node[vtx] at (10.6,0) {};
    \draw[joining edge] (p1) .. controls +(0.65,1.55) and +(-0.65,1.55) ..
      node[pos=0.45,above] {$D$} (z);
    \draw[joining edge] (p2) -- node[midway,below] {$D$} (z)
      -- node[midway,below] {$D$} (p3);
    \draw[densely dashed] (5.18,1.4) -- (5.18,-0.51)
      node[below] {cut};
  \end{tikzpicture}
  \caption{An optimal layout of \(R(c,D)\) for \(c\ge 2D\).
    Each block \(R_i\) is a copy of \(R(c-D,D)\) with its port marked by a filled dot.
    The dashed cut crosses edges of total weight at most \(c-D\) inside \(R_2\)
    and the single joining edge from \(R_1\) to \(z\), of weight \(D\).}
  \label{fig:prescribed-cutwidth}
\end{figure}

\begin{lemma}\label{lem:prescribed-cutwidth}
  For integers \(c\ge D\ge1\) there is a weighted tree \(R(c,D)\)
  of cutwidth \(c\) with a specified leaf, its \emph{port}, first in
  an optimal layout. The other end of this layout is also a leaf.
  Every edge has weight at least \(D\), the maximum weighted degree
  is at most \(3D\), and the tree can be constructed with
  \(O(3^{\lfloor c/D\rfloor})\) vertices.
\end{lemma}
\begin{proof}
  For \(D\le c<2D\), take a single edge of weight \(c\). Otherwise
  join the ports of three copies of \(R(c-D,D)\) to a new vertex
  \(z\) by edges of weight \(D\). Place two copies with their ports
  last, then \(z\), then the third copy with its port first, as in
  \Cref{fig:prescribed-cutwidth}. A cut inside a copy crosses at most
  one joining edge, and the cuts
  between blocks have weight at most \(2D\le c\). Both ends are
  leaves from the base construction, so using one as the next port
  keeps every weighted degree at most \(3D\).

  In any layout, restrict to each copy and choose a prefix cut of
  weight at least \(c-D\). Mark the global position of the last
  vertex of each chosen prefix. At the middle of the three positions,
  the earliest copy has a vertex to the left of the cut and the
  latest copy has one to its right. The path between them avoids
  the middle copy and contributes at least \(D\) to the cut. The
  middle copy contributes at least \(c-D\), giving the matching
  lower bound. Each recursion step triples the number of copies
  and reduces \(c\) by \(D\), giving the size bound.
\end{proof}

\begin{restatable}{theorem}{thmtwd}\label{thm:twd}
  \cw is \(W[1]\)-hard when parameterized by treewidth and maximum
  degree, even on graphs of treewidth at most two.
\end{restatable}
\begin{proof}
  Take a leaf-budget instance with \(N,d,B,L,D\) as above. The
  one-vertex case is immediate. Set \(K=2(B+d)+dL+D\). Replace each
  marked leaf \(v\) by a copy \(R_v=R(K-b(v),D)\), attaching its
  original edge at the port. If both endpoints were marked, join
  the two ports. Denote the resulting weighted tree by \(T'\).

  Suppose the budgets are feasible. We first choose a feasible layout
  of width at most \(2(B+d)+dL\). In any feasible layout, each cut
  next to a marked leaf has weight at most \(B+d\). Reorder each
  maximal run of unmarked vertices within its original positions.
  Its induced forest has a layout of width at most \(dL\). Indeed,
  in each component put a centroid first and recurse on the
  remaining components, in consecutive blocks. Each has at most half
  as many vertices as its parent component, and the active centroid contributes at most
  \(d\) per level. At a cut inside a run, every crossing edge with
  an endpoint outside the run belongs to one of the two boundary
  cuts. Together these contribute at most \(2(B+d)\), counting an
  empty end cut as zero. The reordering preserves each marked load.

  Expand \(v\) into an optimal layout of \(R_v\) with the port at the
  end facing its original neighbour. A cut strictly inside the block
  has external contribution exactly \(\load_\sigma(v)\), where
  \(\sigma\) is the reordered layout. Its weight is at most
  \(b(v)+K-b(v)=K\). Cuts between blocks retain their previous
  weights. Hence \(\cwi{T'}\le K\).

  Conversely, fix a layout of \(T'\) of width at most \(K\). Keep
  the position of each unmarked vertex. Represent a marked \(v\) by
  the position of the last prefix vertex of a cut of weight at least
  \(K-b(v)>0\) in the restricted layout of \(R_v\). These distinct
  positions give a layout \(\pi\) of \(T\). Consider the global cut at the position
  representing \(v\). For an original edge \(xy\) passing over \(v\)
  in this order, choose a vertex representing the earlier endpoint's
  block on the prefix side and one from the later endpoint's block
  on the suffix side. Such vertices exist because each local cut
  used as a representative has nonempty sides. Their path uses
  \(xy\) and edges inside its endpoint blocks. Every edge of the
  path has weight at least the original weight of \(xy\), since
  gadget edges have weight at least \(D\ge d\). These paths avoid
  \(R_v\) and are edge-disjoint for distinct \(xy\), since a marked
  vertex was a leaf. Thus the global cut has weight at least
  \(K-b(v)+\load_\pi(v)\), forcing \(\load_\pi(v)\le b(v)\).

  Finally replace each edge \(xy\) of weight \(w\) by \(w\) paths of
  length two with fresh midpoints. Call the resulting simple graph
  \(G\). A cut separating \(x\) and \(y\) crosses every such path.
  Conversely, in a layout of \(T'\), insert the midpoints immediately
  after the earlier endpoint. Across these insertions each path
  merely exchanges one crossing edge for the other. Hence
  \(\cwi{G}=\cwi{T'}\). The old vertices have degree at most \(4D\)
  and the midpoints have degree two. In a width-one decomposition
  of \(T'\), attach a leaf bag \(\{x,y,z\}\) for each midpoint \(z\)
  to a bag containing \(x,y\). This gives \(\tw(G)\le2\).
  Since \(K/D\le3L+3\), every replacement tree has polynomial size
  in \(N\) with an absolute exponent. The time bound is
  \(D\,N^{O(1)}\) up to the cost of reading the input. For the
  instances of \Cref{lem:packing-budgets}, the resulting maximum
  degree is \(O(k^3)\). This proves the theorem.
\end{proof}

\subsection{W[1]-Hardness of \textsc{Pathwidth} Parameterized by Treewidth and Maximum Degree}
We transfer the preceding hardness result to \textsc{Pathwidth} by encoding every edge
of a layout cut as a distinct vertex in a path-decomposition bag.

\begin{lemma}\label{lem:cutwidth-to-pathwidth}
  Given a graph \(G\), put \(d=\max\{1,\Delta(G)\}\). In polynomial
  time one can construct a graph \(J\) satisfying
  \[
     \pw(J)=\cwi{G}+d-1,\qquad \Delta(J)\le2d,\qquad
     \tw(J)\le\max\{d(\tw(G)+1)-1,\,2d\}.
  \]
\end{lemma}
\begin{proof}
  Replace each \(v\in V(G)\) by a disjoint clique \(C_v\) of size
  \(d\). For each edge \(e=uv\) add a vertex \(x_e\) with
  neighbourhood \(C_u\cup C_v\). Given a layout \(v_1,\ldots,v_n\)
  of \(G\), let \(F_i\) be its \(i\)-th prefix cut as a set of
  edges. Write \(X(F)=\{x_e:e\in F\}\). For the forward inequality,
  we adapt the two-bag construction of van Bevern et al.~\cite[proof of
  Lemma~4.2]{vanBevernDFGR15} for the incidence graph of \(G\).
  For each \(i\) in layout order, we replace \(v_i\) by \(C_{v_i}\)
  in both of its bags to obtain the consecutive bags
  \[
         C_{v_i}\cup X(F_{i-1}),\qquad C_{v_i}\cup X(F_i).
  \]
  If \(e=v_iv_j\) with \(i<j\), then \(x_e\) occurs from the
  second bag of \(v_i\) through the first bag of \(v_j\), inclusive.
  This covers its edges to both cliques. For an optimal layout of \(G\),
  the original bags have size at most \(1+\cwi{G}\). The replacement
  adds \(d-1\) vertices to each bag, giving \(\pw(J)\le\cwi{G}+d-1\).
  \Cref{fig:cutwidth-path-bags} shows the bags for a triangle.

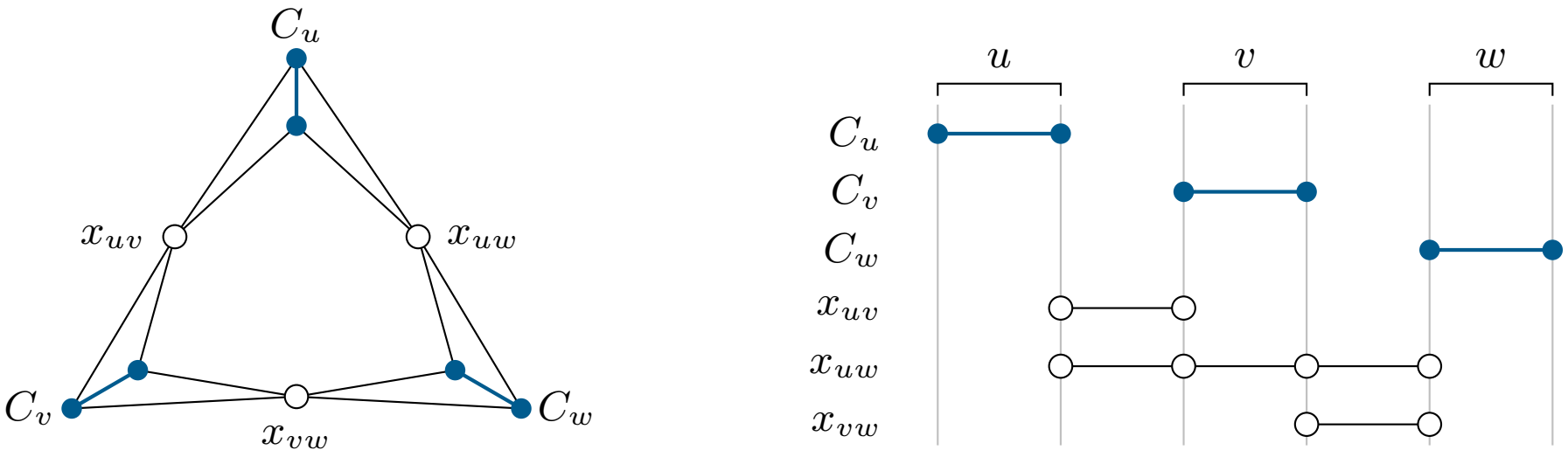
\begin{figure}[hbp]
  \centering
  \begin{tikzpicture}[
      font=\small,
      clique vertex/.style={circle,draw=CatBlue!80!black,fill=CatBlue!80!black,
        inner sep=0pt,minimum size=4pt},
      edge vertex/.style={circle,draw,fill=white,inner sep=0pt,minimum size=5pt}]
    \coordinate (uo) at (1.7,2.77);
    \coordinate (ui) at (1.7,2.26);
    \coordinate (vo) at (0,0.12);
    \coordinate (vi) at (0.50,0.41);
    \coordinate (wo) at (3.40,0.12);
    \coordinate (wi) at (2.90,0.41);
    \coordinate (uv) at (0.78,1.42);
    \coordinate (uw) at (2.62,1.42);
    \coordinate (vw) at (1.70,0.21);
    \foreach \a/\b/\e in {u/v/uv,u/w/uw,v/w/vw}{
      \draw (\a o)--(\e)--(\a i) (\b o)--(\e)--(\b i);
    }
    \foreach \a in {u,v,w}{
      \draw[thick,CatBlue!80!black] (\a o)--(\a i);
      \node[clique vertex] at (\a o) {};
      \node[clique vertex] at (\a i) {};
    }
    \node[above] at (uo) {$C_u$};
    \node[left] at (vo) {$C_v$};
    \node[right] at (wo) {$C_w$};
    \node[edge vertex,label=left:$x_{uv}$] at (uv) {};
    \node[edge vertex,label=right:$x_{uw}$] at (uw) {};
    \node[edge vertex,label=below:$x_{vw}$] at (vw) {};
    \begin{scope}[xshift=6.55cm,x=0.93cm,y=0.44cm]
      \foreach \x in {0,...,5}
        \draw[black!25] (\x,-0.36)--(\x,5.50);
      \foreach \first/\name in {0/u,2/v,4/w}{
        \draw (\first,5.65)--(\first,5.86)--(\first+1,5.86)--(\first+1,5.65);
        \node[above] at (\first+0.5,5.86) {$\name$};
      }
      \foreach \row/\name/\first/\last in {5/u/0/1,4/v/2/3,3/w/4/5}{
        \node[anchor=east] at (-0.32,\row) {$C_{\name}$};
        \draw[thick,CatBlue!80!black] (\first,\row)--(\last,\row);
        \foreach \x in {\first,\last} \node[clique vertex] at (\x,\row) {};
      }
      \foreach \row/\name/\first/\last in {2/uv/1/2,1/uw/1/4,0/vw/3/4}{
        \node[anchor=east] at (-0.32,\row) {$x_{\name}$};
        \draw (\first,\row)--(\last,\row);
        \foreach \x in {\first,...,\last} \node[edge vertex] at (\x,\row) {};
      }
    \end{scope}
  \end{tikzpicture}
  \caption{The graph \(J\) for a triangle \(uvw\) and the path decomposition
    for the layout \((u,v,w)\). Each column is a bag. A dot in a clique row
    stands for both vertices of that clique. For example, the first bag of
    \(v\) is \(C_v\cup\{x_{uv},x_{uw}\}\).}
  \label{fig:cutwidth-path-bags}
\end{figure}

  Conversely, take a path decomposition \((B_1,\ldots,B_t)\) of
  \(J\). The bags containing a whole clique \(C_v\) form a nonempty
  interval \(I_v=[a_v,b_v]\), since pairwise intersecting intervals
  have a common point. For the same reason the interval for each
  \(x_e\) meets the clique intervals of both its endpoints in \(G\).
  Order \(V(G)\) by nondecreasing \(b_v\), breaking ties arbitrarily.
  Fix a nonempty prefix ending at \(v_i\) and put \(r=b_{v_i}\).
  We inject its crossing edges into \(B_r\setminus C_{v_i}\).

  For a crossing edge \(e=uw\) with \(w\) in the suffix, if
  \(a_w>r\), then \(x_e\) meets \(I_u\) at or before \(r\) and
  \(I_w\) after \(r\). Assign \(e\) to \(x_e\in B_r\). Otherwise
  \(a_w\le r\le b_w\), so \(C_w\subseteq B_r\). Assign the crossing
  edges of this second kind at \(w\) to distinct vertices of \(C_w\),
  possible since \(\deg_G(w)\le d\). All assigned vertices are
  distinct and \(B_r\) also contains \(C_{v_i}\). Thus
  \(|B_r|\ge d+|F_i|\), proving the reverse width inequality.

  The clique vertices have degree at most \(2d-1\), and the vertices
  \(x_e\) have degree \(2d\). For the treewidth bound, replace each
  bag of a tree decomposition of \(G\) by the union of its cliques.
  For every \(e=uw\) attach a leaf bag \(C_u\cup C_w\cup\{x_e\}\)
  to a bag containing \(C_u\cup C_w\). This gives the claimed
  width. The construction has \(d|V(G)|+|E(G)|\) vertices.
\end{proof}

\begin{restatable}{theorem}{thmpw}\label{thm:pw-tw}
  \textsc{Pathwidth} is \(W[1]\)-hard when parameterized by treewidth
  and maximum degree, and hence also by treewidth alone.
\end{restatable}
\begin{proof}
  Map the instance \((G,K)\) from \Cref{thm:twd} to
  \((J,K+d-1)\). By \Cref{lem:cutwidth-to-pathwidth}, the two
  instances have the same answer. Since \(\tw(G)\le2\), the new
  treewidth is at most \(3d-1\) and the new maximum degree is at
  most \(2d\). Both are bounded by a function of the packing
  parameter \(k\). The same reduction proves hardness for treewidth
  alone.
\end{proof}

\section{Cutwidth Parameterized by Vertex Integrity}\label{sec:cutwidth-vi}
\begin{figure}[!ht]
\centering
\resizebox{1\textwidth}{!}{%
\begin{tikzpicture}
\tikzstyle{every node}=[font=\fontsize{18.2pt}{23.7pt}\selectfont]
\draw  (1.25,8.875) circle (1.25cm);
\draw  (5,8.875) circle (1.25cm);
\draw  (8.75,8.875) circle (1.25cm);
\draw  (12.5,8.875) circle (1.25cm);
\draw  (16.25,8.875) circle (1.25cm);
\draw  (2.5,8.875) -- (3.75,8.875);
\draw  (6.25,8.875) -- (7.5,8.875);
\draw  (10,8.875) -- (11.25,8.875);
\draw  (13.75,8.875) -- (13.75,8.875);
\draw  (13.75,8.875) -- (15,8.875);
\draw  (8.75,7.625) .. controls (11.25,6.375) and (13.75,6.375) .. (16.125,7.625);
\draw  (1.25,7.625) .. controls (3.75,6.375) and (5,6.375) .. (8.75,7.625);
\draw  (5,7.625) .. controls (7.5,6.375) and (10,6.375) .. (12.5,7.625);
\draw  (1.125,10.125) -- (1.125,10.125);
\draw  (1.25,10.125) .. controls (6.25,12.625) and (11.25,12.625) .. (16.25,10.125);
\draw  (1.25,10.125) .. controls (5.625,11.375) and (8.125,11.375) .. (12.5,10.125);
\draw  (16.25,10.125) .. controls (11.875,11.375) and (9.375,11.375) .. (5,10.125);
\draw  (23.75,8.875) circle (1.25cm);
\draw  (27.5,8.875) circle (1.25cm);
\draw  (31.25,8.875) circle (1.25cm);
\draw  (35,8.875) circle (1.25cm);
\draw  (38.75,8.875) circle (1.25cm);
\draw  (25,8.875) -- (26.25,8.875);
\draw  (28.75,8.875) -- (30,8.875);
\draw  (32.5,8.875) -- (33.75,8.875);
\draw  (36.25,8.875) -- (36.25,8.875);
\draw  (36.25,8.875) -- (37.5,8.875);
\draw  (31.25,7.625) .. controls (33.75,6.375) and (36.25,6.375) .. (38.625,7.625);
\draw  (23.75,7.625) .. controls (26.25,6.375) and (27.5,6.375) .. (31.25,7.625);
\draw  (27.5,7.625) .. controls (30,6.375) and (32.5,6.375) .. (35,7.625);
\draw  (23.625,10.125) -- (23.625,10.125);
\draw  (23.75,10.125) .. controls (28.75,12.625) and (33.75,12.625) .. (38.75,10.125);
\draw  (23.75,10.125) .. controls (28.125,11.375) and (30.625,11.375) .. (35,10.125);
\draw  (38.75,10.125) .. controls (34.375,11.375) and (31.875,11.375) .. (27.5,10.125);
\draw [ color={rgb,255:red,255; green,0; blue,0}, draw opacity=1 ] (20,8.875) circle (1.25cm);
\draw  (83.75,8.875) circle (1.25cm);
\draw  (87.5,8.875) circle (1.25cm);
\draw  (91.25,8.875) circle (1.25cm);
\draw  (95,8.875) circle (1.25cm);
\draw  (98.75,8.875) circle (1.25cm);
\draw  (85,8.875) -- (86.25,8.875);
\draw  (88.75,8.875) -- (90,8.875);
\draw  (92.5,8.875) -- (93.75,8.875);
\draw  (96.25,8.875) -- (96.25,8.875);
\draw  (96.25,8.875) -- (97.5,8.875);
\draw  (91.25,7.625) .. controls (93.75,6.375) and (96.25,6.375) .. (98.625,7.625);
\draw  (83.75,7.625) .. controls (86.25,6.375) and (87.5,6.375) .. (91.25,7.625);
\draw  (87.5,7.625) .. controls (90,6.375) and (92.5,6.375) .. (95,7.625);
\draw  (83.625,10.125) -- (83.625,10.125);
\draw  (83.75,10.125) .. controls (88.75,12.625) and (93.75,12.625) .. (98.75,10.125);
\draw  (83.75,10.125) .. controls (88.125,11.375) and (90.625,11.375) .. (95,10.125);
\draw  (98.75,10.125) .. controls (94.375,11.375) and (91.875,11.375) .. (87.5,10.125);
\draw  (106.25,8.875) circle (1.25cm);
\draw  (110,8.875) circle (1.25cm);
\draw  (113.75,8.875) circle (1.25cm);
\draw  (117.5,8.875) circle (1.25cm);
\draw  (121.25,8.875) circle (1.25cm);
\draw  (107.5,8.875) -- (108.75,8.875);
\draw  (111.25,8.875) -- (112.5,8.875);
\draw  (115,8.875) -- (116.25,8.875);
\draw  (118.75,8.875) -- (118.75,8.875);
\draw  (118.75,8.875) -- (120,8.875);
\draw  (113.75,7.625) .. controls (116.25,6.375) and (118.75,6.375) .. (121.125,7.625);
\draw  (106.25,7.625) .. controls (108.75,6.375) and (110,6.375) .. (113.75,7.625);
\draw  (110,7.625) .. controls (112.5,6.375) and (115,6.375) .. (117.5,7.625);
\draw  (106.125,10.125) -- (106.125,10.125);
\draw  (106.25,10.125) .. controls (111.25,12.625) and (116.25,12.625) .. (121.25,10.125);
\draw  (106.25,10.125) .. controls (110.625,11.375) and (113.125,11.375) .. (117.5,10.125);
\draw  (121.25,10.125) .. controls (116.875,11.375) and (114.375,11.375) .. (110,10.125);
\draw [ color={rgb,255:red,255; green,0; blue,0}, draw opacity=1 ] (102.5,8.875) circle (1.25cm);
\draw [ color={rgb,255:red,255; green,0; blue,0}, draw opacity=1 ] (42.5,8.875) circle (1.25cm);
\draw  (46.25,8.875) circle (1.25cm);
\draw [ color={rgb,255:red,255; green,0; blue,0}, draw opacity=1 ] (80,8.875) circle (1.25cm);
\draw  (76.25,8.875) circle (1.25cm);
\draw [ color={rgb,255:red,255; green,0; blue,0}, draw opacity=1 ] (20,10.125) .. controls (15.625,11.375) and (13.125,11.375) .. (8.75,10.125);
\draw [ color={rgb,255:red,255; green,0; blue,0}, draw opacity=1 ] (12.5,10.125) .. controls (15,11.375) and (17.5,11.375) .. (19.875,10.125);
\draw [ color={rgb,255:red,255; green,0; blue,0}, draw opacity=1 ] (16.25,10.125) .. controls (17.5,10.75) and (18.75,10.75) .. (19.75,10.125);
\draw [ color={rgb,255:red,255; green,0; blue,0}, draw opacity=1 ] (19.875,10.125) .. controls (28.125,15.125) and (38.125,15.125) .. (46.375,10.125);
\draw [ color={rgb,255:red,255; green,0; blue,0}, draw opacity=1 ] (22,9.625) -- (22,9.625);
\draw [ color={rgb,255:red,255; green,0; blue,0}, draw opacity=1 ] (22,9.625) -- (22,9.625);
\draw [ color={rgb,255:red,255; green,0; blue,0}, draw opacity=1 ] (42.5,10.125) .. controls (38.125,11.375) and (35.625,11.375) .. (31.25,10.125);
\draw [ color={rgb,255:red,255; green,0; blue,0}, draw opacity=1 ] (34.875,10.125) .. controls (37.375,11.375) and (39.875,11.375) .. (42.25,10.125);
\draw [ color={rgb,255:red,255; green,0; blue,0}, draw opacity=1 ] (38.75,10.125) .. controls (40.125,10.75) and (41.375,10.75) .. (42.5,10.125);
\draw  (49.625,8.25) -- (49.625,8.25);
\draw [ color={rgb,255:red,255; green,0; blue,0}, draw opacity=1 ] (42.625,10.125) .. controls (44,10.75) and (45.25,10.75) .. (46.375,10.125);
\draw [ color={rgb,255:red,255; green,0; blue,0}, draw opacity=1 ] (80.125,10.125) .. controls (82.625,11.375) and (85.125,11.375) .. (87.5,10.125);
\draw [ color={rgb,255:red,255; green,0; blue,0}, draw opacity=1 ] (76.375,10.125) .. controls (77.75,10.75) and (79,10.75) .. (80.125,10.125);
\draw [ color={rgb,255:red,255; green,0; blue,0}, draw opacity=1 ] (80.125,10.125) .. controls (81.5,10.75) and (82.75,10.75) .. (83.875,10.125);
\draw [ color={rgb,255:red,255; green,0; blue,0}, draw opacity=1 ] (91.25,10.125) .. controls (86.875,11.375) and (84.375,11.375) .. (80,10.125);
\draw [ color={rgb,255:red,255; green,0; blue,0}, draw opacity=1 ] (76.125,10.125) .. controls (84.375,15.125) and (94.375,15.125) .. (102.625,10.125);
\draw [ color={rgb,255:red,255; green,0; blue,0}, draw opacity=1 ] (113.625,10.125) .. controls (109.25,11.375) and (106.75,11.375) .. (102.375,10.125);
\draw [ color={rgb,255:red,255; green,0; blue,0}, draw opacity=1 ] (102.625,10.125) .. controls (105.125,11.375) and (107.625,11.375) .. (110,10.125);
\draw [ color={rgb,255:red,255; green,0; blue,0}, draw opacity=1 ] (102.625,10.125) .. controls (104,10.75) and (105.25,10.75) .. (106.375,10.125);
\draw  (50,8.875) circle (1.25cm);
\draw  (53.75,8.875) circle (1.25cm);
\draw  (57.5,8.875) circle (1.25cm);
\draw  (61.25,8.875) circle (1.25cm);
\draw  (65,8.875) circle (1.25cm);
\draw  (51.25,8.875) -- (52.5,8.875);
\draw  (55,8.875) -- (56.25,8.875);
\draw  (58.75,8.875) -- (60,8.875);
\draw  (62.5,8.875) -- (62.5,8.875);
\draw  (62.5,8.875) -- (63.75,8.875);
\draw  (57.5,7.625) .. controls (60,6.375) and (62.5,6.375) .. (64.875,7.625);
\draw  (50,7.625) .. controls (52.5,6.375) and (53.75,6.375) .. (57.5,7.625);
\draw  (53.625,7.625) .. controls (56.125,6.375) and (58.625,6.375) .. (61.125,7.625);
\draw  (49.875,10.125) -- (49.875,10.125);
\draw  (50,10.125) .. controls (55,12.625) and (60,12.625) .. (65,10.125);
\draw  (50,10.125) .. controls (54.375,11.375) and (56.875,11.375) .. (61.25,10.125);
\draw  (65,10.125) .. controls (60.625,11.375) and (58.125,11.375) .. (53.75,10.125);
\draw  (68.75,8.875) circle (1.25cm);
\draw  (72.5,8.875) circle (1.25cm);
\draw  (53.875,10.125) .. controls (58.875,12.625) and (63.875,12.625) .. (68.875,10.125);
\draw  (57.5,10.125) .. controls (62.5,12.625) and (67.5,12.625) .. (72.5,10.125);
\draw  (57.625,10.125) .. controls (62,11.375) and (64.5,11.375) .. (68.875,10.125);
\draw  (61.375,10.125) .. controls (65.75,11.375) and (68.25,11.375) .. (72.625,10.125);
\draw  (61.25,7.625) .. controls (63.75,6.375) and (66.25,6.375) .. (68.625,7.625);
\draw  (65.125,7.625) .. controls (67.625,6.375) and (70.125,6.375) .. (72.5,7.625);
\draw  (66.25,8.875) -- (67.5,8.875);
\draw  (70,8.875) -- (71.25,8.875);
\draw  (46.375,10.125) .. controls (56.125,16.375) and (66.375,16.5) .. (76.125,10.125);
\draw [ color={rgb,255:red,255; green,0; blue,0}, draw opacity=1 ] (80,3.75) -- (80,3.75);
\draw [ color={rgb,255:red,255; green,0; blue,0}, draw opacity=1 ] (42.875,7.125) -- (42.875,7.125);
\draw [ color={rgb,255:red,255; green,0; blue,0}, draw opacity=1 ] (42.5,7.625) .. controls (45,6.375) and (47.5,6.375) .. (50,7.625);
\draw [ color={rgb,255:red,255; green,0; blue,0}, draw opacity=1 ] (72.5,7.625) .. controls (74.875,6.375) and (77.625,6.375) .. (80,7.625);
\end{tikzpicture}
}%
\caption{A cutwidth-optimal layout of a graph of vertex integrity~$11$. The separator $S$ and its incident edges are shown in \textcolor{red}{red}. In the middle of the layout, the two vertices of an edge component of $G-S$ lie on opposite sides of a seven-vertex component.}
\label{fig:counterexample_cvd}
\end{figure}
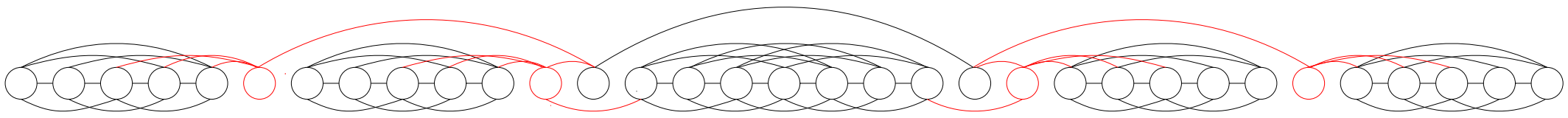

Fix a separator $S$ of $G$. In an optimal layout, vertices of one component of $G-S$ may occur between vertices of another, as illustrated in \Cref{fig:counterexample_cvd}.
We show that some optimal layout orders component blocks lexicographically within each location determined by $S$. The key depends on a block's net change in cut size and its maximum increase above the starting cut.
Counting the blocks of each signature then gives the integer program for \Cref{thm:vi}.

\subsection{Structure of optimal layouts}

Let $\sigma$ be a layout of $G$. Write $s_1,\ldots,s_q$ for the vertices of $S$ in layout order, where $q=\abs{S}$, and let $S_i=\{s_1,\ldots,s_i\}$ for $0\le i\le q$.
A vertex of $G-S$ belongs to \emph{location}~$i$ if exactly $i$ vertices of $S$ precede it.
With these locations and the order within each component fixed, the remaining choice is how to interleave the components' vertex sequences at each location.

The cut after a prefix $P$ belongs to location~$i$ if $P\cap S=S_i$. For each such prefix and each component $C$ of $G-S$, let $U=P\cap V(C)$.
The number of crossing edges incident with $C$ is
\[
  f_{C,i}(U)=\abs{E(U,V(C)\setminus U)}
     +\abs{E(U,S\setminus S_i)}+\abs{E(V(C)\setminus U,S_i)}.
\]
To obtain the size of the cut, we sum these contributions over all components and add $\abs{E(S_i,S\setminus S_i)}$.
Let $w_1,\ldots,w_\ell$ be the vertices of $C$ at location~$i$ in their order in $\sigma$. Let $U_0$ contain precisely the vertices of $C$ at earlier locations and put $U_t=U_0\cup\{w_1,\ldots,w_t\}$.
The \emph{increment chain} of $C$ at location~$i$ consists of
\begin{equation}\label{def:chains}
  d_{C,i,t}=f_{C,i}(U_t)-f_{C,i}(U_{t-1})\qquad (1\le t\le\ell).
\end{equation}
Placing $w_t$ changes the cut by $d_{C,i,t}$ regardless of which vertices of other components have already been placed.
Thus, throughout location~$i$, the cut equals its value at the start of the location plus the sum of the increments placed so far.

A \emph{block} is a nonempty consecutive part of a component's sequence at one location. To compare blocks, we associate a \emph{signature} $(p(A),h(A))$ with any nonempty word $A=(d_1,\ldots,d_m)$ of increments. Its entries are the net change and the maximum prefix sum,
\[
  p(A)=\sum_{t=1}^m d_t,\qquad
  h(A)=\max_{0\le u\le m}\sum_{t=1}^u d_t.
\]
Starting at a cut of size $b$, the word ends at $b+p(A)$ and reaches a maximum of $b+h(A)$, including its initial cut.
Concatenating two words gives $p(AB)=p(A)+p(B)$ and $h(AB)=\max\{h(A),p(A)+h(B)\}$.
We order the words lexicographically by the key of their signature, given by
\begin{equation}\label{def:key}
  \operatorname{key}(p,h)=
  \begin{cases}
    (0,h,p) & \text{if }p\le 0,\\
    (1,p-h,p) & \text{if }p>0.
  \end{cases}
\end{equation}
We write $A\preceq B$ if the key of $A$ is at most that of $B$, and $A\prec B$ for strict inequality. Two words have equal keys exactly when they have the same signature.

For each component and location, start with one block per vertex. While the chain contains consecutive blocks $A,B$ with $B\prec A$, merge the leftmost such pair into $AB$ and recompute its signature.
Each merge shortens the chain. The resulting \emph{normalized blocks} are in nondecreasing key order within their component.
This partition is related to Kurisu's division of job chains into consecutive subchains~\cite[Theorem~4]{Kurisu76}.

\begin{lemma}[Well-structured optimal layouts]\label{lem:canonicalMerge}
  For every layout $\sigma$ there is a layout $\sigma'$ preserving the separator order, the location of every vertex of $G-S$, and the order of the vertices of each component.
  At each location in $\sigma'$, every normalized block occurs consecutively, the blocks appear in nondecreasing lexicographic order of their keys, and the maximum cut is at most the maximum cut at that location in $\sigma$.
  Blocks with equal keys respect the order within each component.
  In particular, there exists an optimal layout with this structure.
\end{lemma}
\begin{proof}
  We first show that for any two words $A,B$,
  \begin{equation}\label{eq:vi-block-exchange}
    A\preceq B \quad\Longrightarrow\quad h(AB)\le h(BA).
  \end{equation}
  Write $(p_A,h_A)$ and $(p_B,h_B)$ for their signatures and suppose $A\preceq B$.
  If $p_A,p_B\le0$, the key order gives $h_A\le h_B$, so $h(AB)\le h_B\le h(BA)$.
  If $p_A\le0<p_B$, then $h(AB)\le\max\{h_A,h_B\}\le h(BA)$.
  In the remaining case $p_A,p_B>0$, the key order gives $p_A-h_A\le p_B-h_B$.
  Thus both $h_A$ and $p_A+h_B$ are at most $p_B+h_A$, proving~\eqref{eq:vi-block-exchange}.

  Fix a location and start with its interleaving in the given layout. We perform the prescribed merges in each chain while keeping every block formed so far consecutive in the interleaving.
  Suppose the next merge joins $A,B$ in one chain, where $B\prec A$. The portion of the interleaving from $A$ to $B$ has the form $AMB$.
  If $M$ is empty, the blocks are already consecutive. Otherwise $M$ consists entirely of blocks of other chains, so both $MAB$ and $ABM$ preserve all chain orders.
  Treat $M$ as one word. If $M\preceq A$, exchange $AM$ for $MA$ by~\eqref{eq:vi-block-exchange}. Otherwise $B\prec A\prec M$, so we may exchange $MB$ for $BM$.
  In each case the peak of the exchanged pair can only decrease and its total increment is the same. We can now fuse $A,B$ without increasing the maximum cut at this location.

  Once all chains have been normalized, any adjacent pair in strictly decreasing key order belongs to different chains. Swapping the pair preserves all chain orders and does not increase the maximum cut by~\eqref{eq:vi-block-exchange}.
  Successive swaps sort the blocks while preserving the order of equal keys within each chain.
  Reordering one location preserves its boundary prefixes and every prefix outside it, so we may apply the construction independently at every location.
  Starting with an optimal layout gives the last assertion.
\end{proof}

\subsection{ILP formulation}

By \Cref{lem:canonicalMerge}, it suffices to choose the separator order, the location of each vertex of $G-S$, and the order within each component. We encode these choices by counting components with the same structure and placement, adapting the approach of Jacobsen et al.~\cite{Jacobsen26} for $\omega$-bounded twin cover.

Let $k=\mathrm{vi}(G)$. We compute a separator $S$ witnessing $k$ in \FPT time~\cite{FellowsS89} and enumerate the orders of $S$. Fix one such order and write $\omega=k-q$, where $q=\abs{S}$. Each component of $G-S$ has at most $\omega$ vertices.
Two components $C,C'$ have the same \emph{type} if there is an isomorphism between $G[S\cup V(C)]$ and $G[S\cup V(C')]$ that fixes $S$ pointwise.
For each type $\type$, choose a representative and let $N_{\type}$ be the number of components of that type. Each representative together with $S$ has at most $k$ vertices, so there are at most $2^{O(k^2)}$ types. To identify a component's type and its isomorphism to the representative, we try all orders of its vertices and take the lexicographically smallest adjacency matrix with $S$ in the fixed order.

For a representative with $r$ vertices, a \emph{scheme} $\gamma$ specifies a permutation of its vertices and the number assigned to each of the $q+1$ locations. The first location takes the initial segment of the prescribed length, and each successive location takes the next segment. The set $\Gamma_{\type}$ of schemes of a representative of type $\type$ therefore has size
\[
  \abs{\Gamma_{\type}}=r!\binom{r+q}{q}=\frac{(r+q)!}{q!}\le k!.
\]
Write $\mathcal A$ for the set of all pairs $\alpha=(\type,\gamma)$ with $\gamma\in\Gamma_{\type}$. For each $\alpha$ and each location, compute the representative's increments by~\eqref{def:chains} and merge the leftmost inversions as in \Cref{lem:canonicalMerge}. This determines the blocks and their signatures for every component assigned to $\alpha$.

The number of edges incident with any one component is at most
\begin{equation}\label{def:maxCumulativeIncrement}
  D=q\omega+\binom{\omega}{2}\le k^2.
\end{equation}
Every component contribution $f_{C,i}(U)$ lies in $[0,D]$. Each prefix sum of a block is the difference of two such contributions, so its signature $(p,h)$ satisfies $-D\le p\le D$ and $\max(0,p)\le h\le D$. List the signatures in increasing key order as $(p_1,h_1),\ldots,(p_R,h_R)$, where $R\le(2D+1)(D+1)=O(k^4)$. For a pair $\alpha$ and a location $i$, precompute two quantities. Let $a_{\alpha,i}=f_{C,i}(U)$ for the representative $C$, where $U$ consists of its vertices assigned to earlier locations. Let $m_{\alpha,i,j}$ count the normalized blocks of signature $(p_j,h_j)$ in location $i$.

For each pair $\alpha$, introduce a nonnegative integer variable $x_{\alpha}$ counting its components. For $0\le i\le q$ and $j\in[R]$, define
\begin{align*}
  M_{i,j}(x)&=\sum_{\alpha\in\mathcal A}m_{\alpha,i,j}x_{\alpha},\\
  B_i(x)&=\abs{E(S_i,S\setminus S_i)}+\sum_{\alpha\in\mathcal A}a_{\alpha,i}x_{\alpha},\\
  L_{i,j}(x)&=B_i(x)+\sum_{\ell<j}p_{\ell}M_{i,\ell}(x).
\end{align*}
Here $M_{i,j}(x)$ counts the blocks of signature $(p_j,h_j)$ in location $i$, and $B_i(x)$ is the cut size at the start of that location. In key order, the cut just before the first block of signature $(p_j,h_j)$ has size $L_{i,j}(x)$ whenever that signature occurs.

\begin{lemma}\label{lem:maxValue}
  Suppose $M\ge1$ consecutive blocks have signature $(p,h)$ and the cut before the first block has size $L$. The largest cut over this run of blocks has size $L+h+(M-1)\max(0,p)$.
\end{lemma}
\begin{proof}
  For $0\le t<M$, the $(t+1)$-st block starts at $L+tp$ and reaches $L+tp+h$. This last expression is largest at $t=0$ if $p\le0$ and at $t=M-1$ if $p>0$.
\end{proof}

We guess the set $\mathcal B\subseteq\{0,\ldots,q\}\times[R]$ of location--signature pairs that occur. For each guess we minimize an integer $c\in\{0,\ldots,\abs{E}\}$ subject to
\begin{equation}\label{equ:constraintc}
\begin{aligned}
  \sum_{\gamma\in\Gamma_{\type}}x_{(\type,\gamma)}
       &=N_{\type} &&\text{for each type $\type$},\\
  M_{i,j}(x)&\ge1 &&\text{for }(i,j)\in\mathcal B,\\
  M_{i,j}(x)&=0 &&\text{for }(i,j)\notin\mathcal B,\\
  c&\ge B_i(x) &&\text{for }0\le i\le q,\\
  c&\ge L_{i,j}(x)+h_j+(M_{i,j}(x)-1)\max(0,p_j)
       &&\text{for }(i,j)\in\mathcal B.
\end{aligned}
\end{equation}
The cut at the start of a location is included even when the location is empty. The last row bounds the peak of each nonempty run by \Cref{lem:maxValue}. All constraints are linear, since the signatures are fixed and $M_{i,j}$, $B_i$, and $L_{i,j}$ are affine in $x$.

\begin{restatable}{theorem}{thmvi}\label{thm:vi}
  \cw is \FPT when parameterized by vertex integrity.
\end{restatable}
\begin{proof}
  By \Cref{lem:canonicalMerge}, there is an optimal layout whose normalized blocks occur in key order at every location. Fix its separator order and let $x_{(\type,\gamma)}$ count the components of type $\type$ with scheme $\gamma$ in this layout. For its support $\mathcal B$, these counts satisfy~\eqref{equ:constraintc} with $c=\cwi{G}$.

  Conversely, take a feasible solution for a fixed order and support. For each type $\type$, partition its components according to the counts $x_{(\type,\gamma)}$ and transfer the representative schemes to these components via the corresponding isomorphisms. At each location, place the normalized blocks in key order, preserving each component's block order among ties, and expand each block in its prescribed vertex order. Insert the separator vertices between successive locations. Every prefix ends either at the start of a location or within a run of blocks. Its cut size is therefore bounded by $c$ by~\eqref{equ:constraintc}. Keeping a solution of minimum $c$ among all feasible guesses and reconstructing its layout gives an optimal layout of $G$.

  There are at most $k!$ separator orders and at most $2^{(q+1)R}=2^{O(k^5)}$ support guesses per order. Each program has $\abs{\mathcal A}+1\le 2^{O(k^2)}$ variables. In addition to the variable bounds, it has one constraint per type and $O((q+1)R)$ further constraints. All block data have size bounded in terms of $k$, and the type counts and the bound on $c$ have $O(\log(\abs{V}+1))$ bits. Lenstra's fixed-dimension ILP algorithm~\cite{Lenstra83}, with binary search over $c$, therefore solves each program in \FPT time. Including the computation of representatives and the reconstruction of the layout, the total running time is $f(k)(\abs{V}+\abs{E})^{O(1)}$ for some computable $f$.
\end{proof}

\section{\cw Parameterized by Neighborhood Diversity}\label{sec:cutwidth-nd}
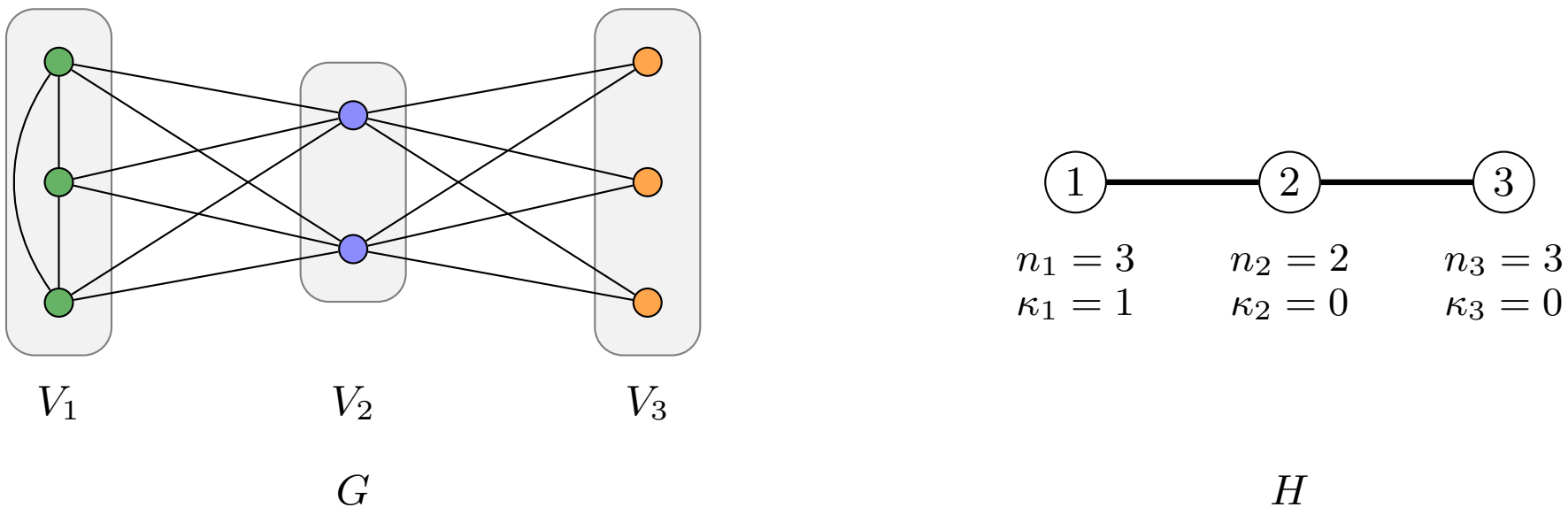
\begin{figure}[t]
\centering
\begin{tikzpicture}[x=1cm,y=1cm]
  \begin{scope}
    \foreach \i/\y in {1/0.9,2/0,3/-0.9} \node[cvtx] (c\i) at (0,\y) {};
    \draw (c1)--(c2)--(c3); \draw (c1) to[bend right=35] (c3);
    \foreach \i/\y in {1/0.5,2/-0.5} \node[avtx] (a\i) at (2.2,\y) {};
    \foreach \i/\y in {1/0.9,2/0,3/-0.9} \node[bvtx] (b\i) at (4.4,\y) {};
    \foreach \i in {1,2,3} \foreach \j in {1,2} {\draw (c\i)--(a\j); \draw (b\i)--(a\j);}
    \begin{scope}[on background layer]
      \node[draw=gray,rounded corners=6pt,fit=(c1)(c3),inner sep=8pt,fill=gray!10] (T1) {};
      \node[draw=gray,rounded corners=6pt,fit=(a1)(a2),inner sep=8pt,fill=gray!10] (T2) {};
      \node[draw=gray,rounded corners=6pt,fit=(b1)(b3),inner sep=8pt,fill=gray!10] (T3) {};
    \end{scope}
    \node[below=1mm of T1,font=\small] {$V_1$};
    \node[below=5mm of T2,font=\small] {$V_2$};
    \node[below=1mm of T3,font=\small] {$V_3$};
    \node[font=\small] at (2.2,-2.3) {$G$};
  \end{scope}
  \begin{scope}[xshift=7.6cm]
    \node[draw,circle,inner sep=2pt,font=\small] (h1) at (0,0) {$1$};
    \node[draw,circle,inner sep=2pt,font=\small] (h2) at (1.6,0) {$2$};
    \node[draw,circle,inner sep=2pt,font=\small] (h3) at (3.2,0) {$3$};
    \draw[very thick] (h1)--(h2)--(h3);
    \node[font=\footnotesize,align=center] at (0,-0.75) {$n_1=3$\\$\kappa_1=1$};
    \node[font=\footnotesize,align=center] at (1.6,-0.75) {$n_2=2$\\$\kappa_2=0$};
    \node[font=\footnotesize,align=center] at (3.2,-0.75) {$n_3=3$\\$\kappa_3=0$};
    \node[font=\small] at (1.6,-2.3) {$H$};
  \end{scope}
\end{tikzpicture}
\caption{A graph $G$ with $\nd(G)=3$ and its type description. $V_1$ is a clique type, $V_2$ and $V_3$ are
independent types.}\label{fig:types}
\end{figure}

In this section, we prove \Cref{thm:nd}.
Throughout the section, the equivalence classes of the twin relation (\Cref{def:twins}) are the \emph{types} of the vertices of graph $G$.
Let $V_1,\dots,V_k$ denote these types and let $n_i=|V_i|$. By \Cref{def:nd}, we have $k = \nd(G)$. 
\begin{proposition}[{\cite[Theorem 7]{Lampis12}}]\label{lem:nd_types}
    Every type is a clique or an independent set of $G$ and for any two distinct types $V_i,V_j$ either all or none of the pairs $\{u,w\}$ with $u\in V_i$, $w\in V_j$ are edges of~$G$.
    Furthermore, the equivalence classes of the twin relation, i.e., the sets $V_1,\dots,V_k$ can be computed in polynomial time.
\end{proposition}
We call $V_i$ a \emph{clique type} and set $\kappa_i=1$ if $V_i$ is a clique. This includes every type with $n_i=1$.
Otherwise, $V_i$ is an \emph{independent type} and $\kappa_i=0$.
The \emph{type graph} $H$ has the vertex set $[k]$, and $ij\in E(H)$ for $i\ne j$ if and only if the vertices of $V_i$ are adjacent to the vertices of~$V_j$.
We write $N_H(i)$ for the neighborhood of $i$ in~$H$ (\Cref{fig:types}).

In a layout, the cut changes from one prefix to the next by the following quantity.
\begin{definition}[Rank and Label]\label{def:rank}
  For $v\in V$ and $P\subseteq V\setminus\set{v}$, the \emph{rank of $v$ at $P$} is
  \[
    \rk_v(P)=\abs{N(v)\setminus P}-\abs{N(v)\cap P}.
  \]
  For a layout $\sigma=(v_1,\dots,v_n)$, the \emph{rank of $v_t$ in $\sigma$} is $\rk_\sigma(v_t)=\rk_{v_t}(P_{t-1})$.
  A vertex $v$ has \emph{label} $\lplus$ in $\sigma$ if $\rk_\sigma(v)\ge0$ and label $\lminus$ if $\rk_\sigma(v)<0$.
\end{definition}
\begin{observation}\label{obs:rank}
Let $v\in V$ and $P\subseteq P'\subseteq V\setminus\{v\}$.  Then $\cut(P\cup\set{v})=\cut(P)+\rk_v(P)$ and $\rk_v(P')\le \rk_v(P)$.
Consequently, $\cut(P_t)=\sum_{s\le t}\rk_\sigma(v_s)$ for every layout $\sigma=(v_1,\dots,v_n)$ and every $t\in[n]_0$.
\end{observation}
\begin{proof}
  When $v$ is added to $P$, the edges from $v$ to $N(v)\setminus P$ start to leave the prefix, the edges from $v$ to $N(v)\cap P$ stop leaving it, and no other edge changes its status.
  The inequality holds since $N(v)\cap P\subseteq N(v)\cap P'$, and the last statement follows by induction on $t$.
\end{proof}

Vertices of the same type are interchangeable.
Hence, cuts and ranks depend only on the number of vertices of each type in the prefix $P$.
\begin{definition}\label{def:FR}
  The \emph{count vector} of a set $P\subseteq V$ is $x(P)=\paren[\big]{\abs{P\cap V_1},\dots,\abs{P\cap V_k}}$.
  For $x\in\mathbb{R}^k$ and $i\in[k]$, let
  \begin{align}
    F(x)&\coloneqq\sum_{i\in[k]}\kappa_i\,x_i\,(n_i-x_i)+\sum_{ij\in E(H)}\paren[\big]{n_j x_i+n_i x_j-2x_ix_j},\label{eq:F}\\
    \Rk_i(x)&\coloneqq\kappa_i\,(n_i-1-2x_i)+\sum_{j\in N_H(i)}(n_j-2x_j).\label{eq:R}
  \end{align}
\end{definition}

\begin{lemma}\label{lem:FR}
  Let $P\subseteq V$ and $x=x(P)$.
  Then $\cut(P)=F(x)$, and $\rk_v(P)=\Rk_i(x)$ for every $i\in[k]$ and every $v\in V_i\setminus P$.
\end{lemma}
\begin{proof}
  An edge inside a clique type $V_i$ leaves $P$ if and only if exactly one of its endpoints is in $P$. There are $x_i(n_i-x_i)$ such edges.
  For $ij\in E(H)$, all pairs between $V_i$ and $V_j$ are edges, and $x_i(n_j-x_j)+x_j(n_i-x_i)$ of them leave $P$.
  By \Cref{lem:nd_types}, there are no other edges.
  This proves $\cut(P)=F(x)$.

  Let $v\in V_i\setminus P$.
  If $\kappa_i=1$, then $v$ has $n_i-1$ neighbors in $V_i$, of which $x_i$ are in $P$.
  For each $j\in N_H(i)$, $v$ has $n_j$ neighbors in $V_j$, of which $x_j$ are in $P$.
  There are no other neighbors, so $\rk_v(P)=\Rk_i(x)$.
\end{proof}

The function $\Rk_i$ is non-increasing in every coordinate, and with $e_i$ denoting the $i$-th unit vector, we have
\begin{equation}\label{eq:Rstep}
  \Rk_i(x+q\,e_i)=\Rk_i(x)-2\kappa_i\,q\qquad\text{for all }x\in\mathbb{R}^k\text{ and } q\in\mathbb{R}.
\end{equation}
Note that $\Rk_i(x)$ does not depend on $x_i$ if $V_i$ is an independent type.
\begin{observation}\label{obs:sametype}
  Let $u,w\in V_i$ such that $u$ precedes $w$ in a layout $\sigma$.
  Then $\rk_\sigma(w)\le\rk_\sigma(u)-2\kappa_i$, with equality if $u$ and $w$ are consecutive in $\sigma$.
\end{observation}

\subsection{Structural Results}
The purpose of this subsection is to prove there exists an ordering with a special structure. 

We use and extend known results by Gorzny and Bakken.
Recall from \Cref{sec:twin-cover} that a layout is \emph{clean} if every maximal set of true twins appears consecutively, and that there is a clean optimal layout for \cw~\cite[Theorem~6]{GorznyB19}. In this setting, the sets of true twins are the clique types.
The analogous statement for false twins, i.e., independent types, is false: in every optimal layout of a star $K_{1,q}$ with $q\ge2$, the center lies between two leaves~\cite[Figure~3.5]{gorzny22phd}.
However, Bakken~\cite[Lemma~9]{Bakken18} showed that there exists an optimal layout where all types are placed in at most two sets of consecutive vertices.
We need both properties simultaneously: 
\begin{definition}[Canonical layouts]
    Let $\sigma$ be a layout of $G$. A \emph{block} of a type $V_i$ in $\sigma$ is a maximal set of vertices of $V_i$ that are consecutive in $\sigma$. The layout $\sigma$ is \emph{canonical} if every clique type has exactly one block and every independent type has at most two blocks.
\end{definition}

To obtain this, we use the following lemma.
We write layouts as concatenations of sequences of vertices and use set notations.
Within each sequence, the order of the vertices is arbitrary but fixed.
\begin{lemma}[Shifting vertices of an independent type]\label{lem:shift}
  Let $V_i$ be an independent type, let $P, B, M, Q$ be sequences of vertices with $V = P \sqcup B \sqcup M \sqcup Q$ such that $B$ is non-empty and $B \subseteq V_i$ and consider the layouts $\sigma = P\,B\,M\,Q$ and $\sigma' = P\,M\,B\,Q$.
  \begin{enumerate}[(i)]
    \item If $\Rk_i(x(P\cup M))\ge0$, then $\cwi{\sigma'}\le\cwi{\sigma}$.
    \item If $\Rk_i(x(P))<0$, then $\cwi{\sigma}\le\cwi{\sigma'}$.
  \end{enumerate}
  Moreover, the vertices of $B$ have rank $\Rk_i(x(P))$ in $\sigma$ and rank $\Rk_i(x(P\cup M))$ in $\sigma'$.
\end{lemma}
\begin{proof}
 Since $V_i$ is an independent type, $\kappa_i = 0$ and $\Rk_i(x)$ does not depend on $x_i$. Consequently, for every subset $X \subseteq V$ and every subset $B' \subseteq B \setminus X$, all vertices in $B'$ have the same rank $\Rk_i(x(X))$. \Cref{obs:rank} and \Cref{lem:FR} yield
  \begin{equation}\label{eq:addblock}
    \cut(X \cup B') = \cut(X) + \abs{B'} \cdot \Rk_i(x(X)).
  \end{equation}
  This shows the statement on the ranks.

  To prove~(i), assume $\Rk_i(x(P \cup M)) \ge 0$ and let $Y$ be the vertex set of a prefix of $\sigma'$. If $Y \subseteq P$ or $P \cup M \cup B \subseteq Y$, then $Y$ is also the vertex set of a prefix of $\sigma$, so $\cut(Y) \le \cwi{\sigma}$. Otherwise, $Y$ has one of two forms. If $Y = P \cup M'$ for a non-empty prefix $M'$ of $M$, then $x(P \cup M') \le x(P \cup M)$ component-wise, so the monotonicity of $\Rk_i$ gives $\Rk_i(x(P \cup M')) \ge \Rk_i(x(P \cup M)) \ge 0$. Applying~\eqref{eq:addblock} with $X = P \cup M'$ and $B' = B$ yields
  \[
    \cut(P \cup M') \le \cut(P \cup M') + \abs{B} \cdot \Rk_i(x(P \cup M')) = \cut(P \cup B \cup M') \le \cwi{\sigma},
  \]
  since $P \cup B \cup M'$ is the vertex set of a prefix of $\sigma$. If instead $Y = P \cup M \cup B'$ for a non-empty prefix $B'$ of $B$, then $\abs{B'} < \abs{B}$ and $\Rk_i(x(P \cup M)) \ge 0$, so applying~\eqref{eq:addblock} with $X = P \cup M$ to both $B'$ and $B$ gives
  \begin{align*}
      \cut(P \cup M \cup B') &= \cut(P \cup M) + \abs{B'} \cdot \Rk_i(x(P \cup M)) \\
      &\le \cut(P \cup M) + \abs{B} \cdot \Rk_i(x(P \cup M)) = \cut(P \cup B \cup M) \le \cwi{\sigma}.
  \end{align*}
  Taking the maximum over all prefixes of $\sigma'$ yields $\cwi{\sigma'} \le \cwi{\sigma}$.
    
To prove~(ii), assume $\Rk_i(x(P)) < 0$ and let $Y$ be the vertex set of a prefix of $\sigma$. Again, if $Y \subseteq P$ or $P \cup B \cup M \subseteq Y$, then $Y$ is also the vertex set of a prefix of $\sigma'$, so $\cut(Y) \le \cwi{\sigma'}$. Otherwise, $Y$ has one of two forms. If $Y = P \cup B'$ for a non-empty prefix $B'$ of $B$, then $\abs{B'} > 0$ and $\Rk_i(x(P)) < 0$, so~\eqref{eq:addblock} with $X = P$ gives
  \[
    \cut(P \cup B') = \cut(P) + \abs{B'} \cdot \Rk_i(x(P)) < \cut(P) \le \cwi{\sigma'}.
  \]
  If instead $Y = P \cup B \cup M'$ for a non-empty prefix $M'$ of $M$, then $x(P) \le x(P \cup M')$ component-wise, so $\Rk_i(x(P \cup M')) \le \Rk_i(x(P)) < 0$. Applying~\eqref{eq:addblock} with $X = P \cup M'$ and $B' = B$ gives
  \[
    \cut(P \cup B \cup M') = \cut(P \cup M') + \abs{B} \cdot \Rk_i(x(P \cup M')) < \cut(P \cup M') \le \cwi{\sigma'},
  \]
  as $P \cup M'$ is the vertex set of a prefix of $\sigma'$. Taking the maximum over all prefixes of $\sigma$ yields $\cwi{\sigma} \le \cwi{\sigma'}$.
\end{proof}
    
To show that a canonical optimal layout always exists, we start from a clean optimal layout, and repeatedly apply \Cref{lem:shift}.

\begin{lemma}[Canonical optimal layouts; combining \cite{Bakken18} and \cite{gorzny22phd}]\label{lem:canonical}
Every graph has an optimal layout that is canonical.
\end{lemma}
\begin{proof}
  Let $\sigma_0$ be a clean optimal layout of $G$, so every clique type has exactly one block in $\sigma_0$.
  We process the independent types one after another.
  Let $V_i$ be an independent type, and let $u_1,\dots,u_{n_i}$ be its vertices in the order of the current layout, starting with $\sigma_0$.
  By \Cref{obs:sametype}, all vertices of a block of $V_i$ have the same rank and hence the same label.
  Moreover, the ranks of the vertices of $V_i$ are non-increasing along the layout, so all blocks of $V_i$ with label $\lplus$ precede all blocks of $V_i$ with label $\lminus$.

  We now first shift all vertices of $V_i$ with label $\lplus$ into a single block and then do the same with vertices having label $\lminus$.
  While $V_i$ has at least two blocks with label $\lplus$, let $B$ be the first block of $V_i$ and $B'$ the second one.
  Let $P$ be the prefix left of $B$, and let $M$ be the sequence of vertices between $B$ and $B'$.
  We shift $B$ directly behind $M$.
  Since $V_i$ is an independent type, $\Rk_i$ does not depend on the $i$-th coordinate, and hence $\Rk_i(x(P\cup M))=\Rk_i(x(P\cup B\cup M)) \geq 0$ is the rank of the vertices of $B'$.
  By \Cref{lem:shift}~(i), the cutwidth does not increase, and the vertices of $B$ still have label $\lplus$.
  Now $B$ and $B'$ form a single block.
  Repeat this until all vertices of $V_i$ with label $\lplus$ are placed contiguously.

  Analogously, while $V_i$ has at least two blocks with label $\lminus$, let $B$ be the last block of $V_i$ and $B'$ the block of $V_i$ before it.
  Let $P$ be the prefix that ends with $B'$, and let $M$ be the sequence of vertices between $B'$ and $B$.
  We shift $B$ directly in front of $M$.
  Now $\Rk_i(x(P))=\Rk_i(x(P\setminus B'))<0$ is the rank of the vertices of $B'$.
  By \Cref{lem:shift}~(ii), the cutwidth does not increase, and the vertices of $B$ still have label $\lminus$.
  Now $B'$ and $B$ form a single block.
  Repeat this until all vertices of $V_i$ with label $\lminus$ are placed contiguously.

  In both cases, $M$ contains no vertex of $V_i$, so the ranks of the other vertices of $V_i$ do not change.
  Every shifted block is inserted directly next to another block of $V_i$.
  So no block of another type is split, and the number of blocks of every other type does not increase.
  Hence, after all independent types have been processed, the layout is canonical, and it is still optimal.
\end{proof}

We now consider how the cut behaves throughout a layout.
\begin{definition}[Valleys and Crossings]
  Let $\sigma=(v_1,\dots,v_n)$ be a layout.
  An index $t\in[n-1]$ is a \emph{valley} of $\sigma$ if $v_t$ has label $\lminus$ and $v_{t+1}$ has label $\lplus$.
  A type $V_i$ \emph{crosses} the valley $t$ if both $V_i\cap P_t$ and $V_i\setminus P_t$ are non-empty.
\end{definition}
By \Cref{obs:sametype}, the labels within a block are either all equal or, in a block of a clique type, change once from $\lplus$ to $\lminus$.
Hence, if $t$ is a valley, then $v_t$ and $v_{t+1}$ belong to different blocks and thus to different types.

\begin{figure}[t]
  \centering
  \begin{tikzpicture}[x=0.59cm,y=0.42cm]
    \draw[->] (0,0)--(21.2,0) node[right,font=\small]{prefix};
    \draw[->] (0,0)--(0,9.2) node[above,font=\small]{$\cut$};
    \coordinate (p0) at (0,0);
    \foreach \i/\y [count=\c from 1] in {1/2,2/4,3/5,4/5,5/4,6/2,7/1,8/3,9/5,10/7,11/8,12/6,13/5,14/4,15/4,16/5,17/6,18/4,19/2,20/0}
       \coordinate (p\c) at (\i,\y);
    \draw[thick] (p0)\foreach \c in {1,...,20}{--(p\c)};
    \foreach \c in {0,...,20} \fill (p\c) circle (1.3pt);
    \foreach \x in {7,14}{
       \draw[dashed,red!70!black,thick] (\x,-1.7)--(\x,8.9);
    }
    \node[font=\footnotesize,red!70!black,anchor=south] at (7,8.8) {valley};
    \node[font=\footnotesize,red!70!black,anchor=south] at (14,8.8) {valley};
    \foreach \x/\l in {0.5/+,1.5/+,2.5/+,3.5/+,4.5/-,5.5/-,6.5/-,7.5/+,8.5/+,9.5/+,10.5/+,11.5/-,12.5/-,13.5/-,14.5/+,15.5/+,16.5/+,17.5/-,18.5/-,19.5/-}
       \node[font=\scriptsize] at (\x,-0.6) {$\l$};
    \draw[decorate,decoration={brace,mirror,amplitude=4pt}] (0.1,-1.3)--(6.9,-1.3) node[midway,below=4pt,font=\small]{segment $1$};
    \draw[decorate,decoration={brace,mirror,amplitude=4pt}] (7.1,-1.3)--(13.9,-1.3) node[midway,below=4pt,font=\small]{segment $2$};
    \draw[decorate,decoration={brace,mirror,amplitude=4pt}] (14.1,-1.3)--(19.9,-1.3) node[midway,below=4pt,font=\small]{segment $3$};
    \foreach \c in {4,11,17} \node[circle,draw=blue!70!black,thick,inner sep=2.2pt] at (p\c) {};
  \end{tikzpicture}
  \caption{The sequence of cuts of a layout. The labels of the vertices are shown below the axis. Cutting the layout at its valleys yields segments. In each segment, the cuts are non-decreasing up to a peak (circled) and decreasing afterwards. In the layout of \Cref{lem:nocrossing}, every type lies entirely in one segment.}\label{fig:segments}
\end{figure}
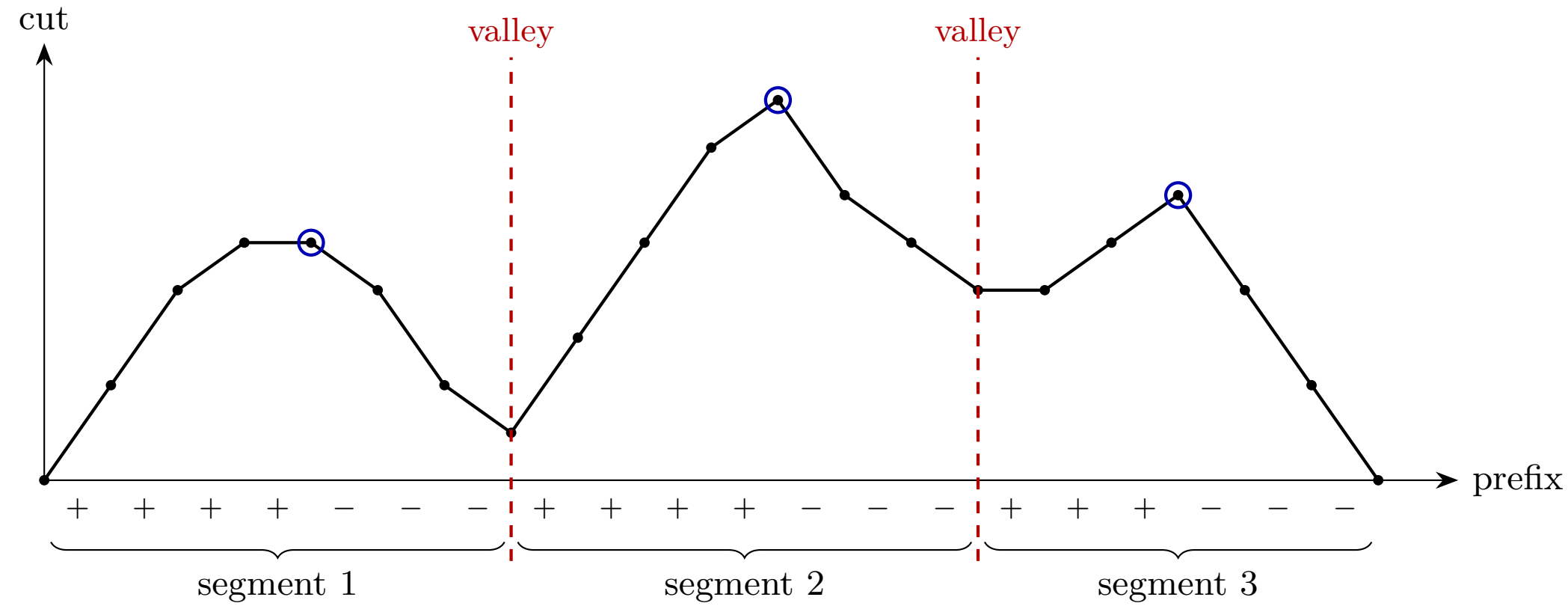

    Our goal is an optimal canonical layout in which no type crosses a valley. Such a layout exists as shown by the following lemma.

\begin{lemma}[No valley crossings]\label{lem:nocrossing}
  Every graph has an optimal canonical layout in which no type crosses a valley.
\end{lemma}

\begin{figure}[t]
    \centering
    \begin{tikzpicture}[x=1cm,y=1cm]
      \node[anchor=east,font=\small] at (-0.3,3.0) {$\sigma$:};
      \node[wordbox,minimum width=1.5cm] (P) at (0.75,3.0) {$P$};
      \node[wordbox,minimum width=1.1cm,fill=blue!25] (B1) at (2.05,3.0) {$B_1$};
      \node[wordbox,minimum width=2.4cm] (M1) at (3.8,3.0) {$M_1$};
      \node[wordbox,minimum width=2.4cm] (M2) at (6.2,3.0) {$M_2$};
      \node[wordbox,minimum width=1.1cm,fill=blue!25] (B2) at (7.95,3.0) {$B_2$};
      \node[wordbox,minimum width=1.5cm] (Q) at (9.25,3.0) {$Q$};
      \draw[dashed,red!70!black,thick] (5.0,3.45)--(5.0,2.1);
      \node[font=\footnotesize,red!70!black] at (5.0,1.95) {valley $t$};
      \node[font=\scriptsize] at (4.8,2.45) {$-$};
      \node[font=\scriptsize] at (5.2,2.45) {$+$};
      \draw[->,thick] (B1.north) to[out=60,in=120] node[pos=.5,above,font=\footnotesize]{if $\Rk_i(x(P_t))\ge0$} (4.93,3.4);
      \draw[->,thick] (B2.north) to[out=120,in=60] node[pos=.5,above,font=\footnotesize]{if $\Rk_i(x(P_t))<0$} (5.07,3.4);
      \node[anchor=east,font=\small,align=right] at (-0.3,1.1) {$\sigma'$ if $\Rk_i(x(P_t))\ge0$:};
      \node[wordbox,minimum width=1.5cm] at (0.75,1.1) {$P$};
      \node[wordbox,minimum width=2.4cm] at (2.7,1.1) {$M_1$};
      \node[wordbox,minimum width=1.1cm,fill=blue!25] (B1r) at (4.45,1.1) {$B_1$};
      \node[wordbox,minimum width=2.4cm] at (6.2,1.1) {$M_2$};
      \node[wordbox,minimum width=1.1cm,fill=blue!25] at (7.95,1.1) {$B_2$};
      \node[wordbox,minimum width=1.5cm] at (9.25,1.1) {$Q$};
      \node[anchor=east,font=\small,align=right] at (-0.3,0.2) {$\sigma'$ if $\Rk_i(x(P_t))<0$:};
      \node[wordbox,minimum width=1.5cm] at (0.75,0.2) {$P$};
      \node[wordbox,minimum width=1.1cm,fill=blue!25] at (2.05,0.2) {$B_1$};
      \node[wordbox,minimum width=2.4cm] at (3.8,0.2) {$M_1$};
      \node[wordbox,minimum width=1.1cm,fill=blue!25] (B2l) at (5.55,0.2) {$B_2$};
      \node[wordbox,minimum width=2.4cm] at (7.3,0.2) {$M_2$};
      \node[wordbox,minimum width=1.5cm] at (9.25,0.2) {$Q$};

    \draw[dashed,red!70!black,thick] (3.9,1.55)--(3.9,0.65);
    \draw[dashed,red!70!black,thick] (6.1,0.65)--(6.1,-0.25);
    \end{tikzpicture}
    \caption{The shift in Lemma~\ref{lem:nocrossing}. An independent type with blocks $B_1,B_2$ crosses the valley
    $t$. Depending on the sign of $\Rk_i(x(P_t))$, the first block is shifted right or the second block is
    shifted left to the valley. Neither shift increases the cutwidth or $\Phi$, and each removes a crossing.}\label{fig:valley}
    \end{figure}
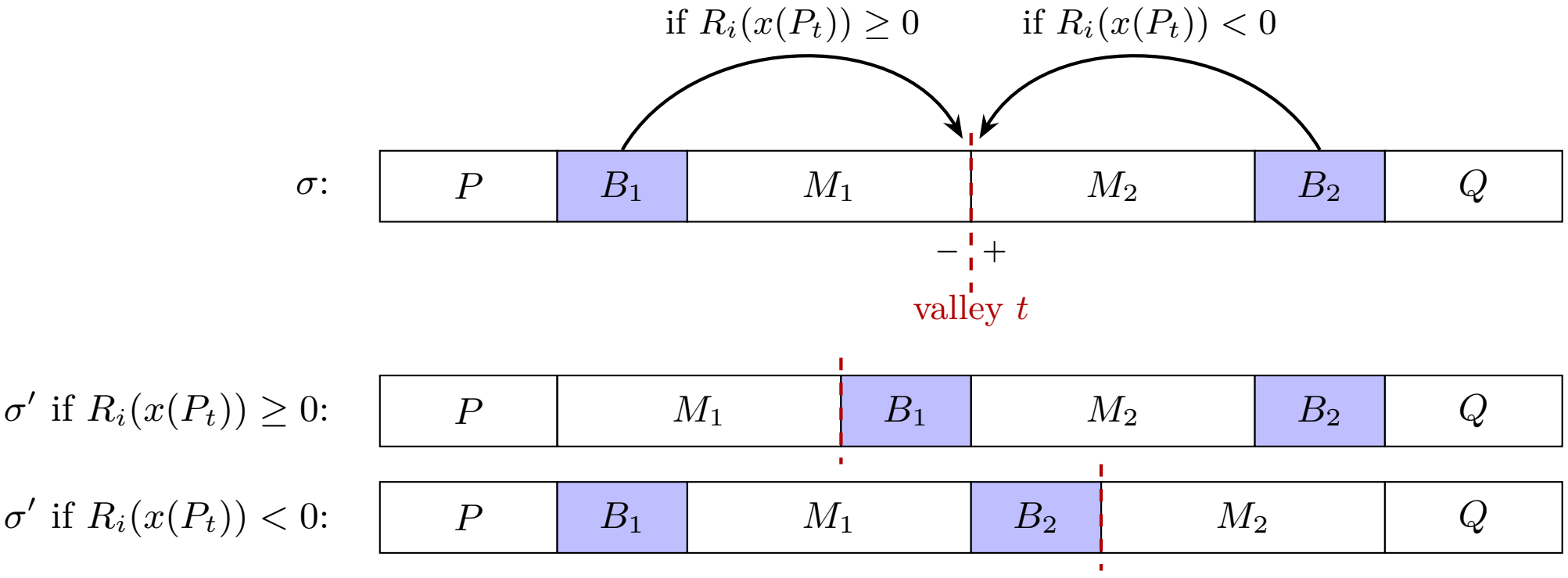

\begin{proof}
  For a layout $\sigma$ and a set $X\subseteq V$, let
  \[
    \Phi_\sigma(X)\coloneqq\sum_{v\in X}\paren[\big]{2\rk_\sigma(v)+1}
    \qquad\text{and}\qquad
    \Phi(\sigma)\coloneqq\max_{X\subseteq V}\Phi_\sigma(X).
  \]
  Since the ranks are integers, the summand of $v$ is strictly positive if $v$ has label $\lplus$ and negative otherwise.
  Hence, the set of vertices with label $\lplus$ in $\sigma$ is the unique set $X$ with $\Phi_\sigma(X)=\Phi(\sigma)$.

  \begin{claim}\label{clm:potential}
    Let $\sigma=P\,B\,M\,Q$ and $\sigma'=P\,M\,B\,Q$ be layouts of $G$, and let $S$ and $S'$ be the sets of vertices with label $\lplus$ in $\sigma$ and in $\sigma'$, respectively.
    \begin{enumerate}[(i)]
      \item If $B\subseteq S'$, then $\Phi(\sigma')\le\Phi(\sigma)$.
      \item If $B\cap S=\emptyset$, then $\Phi(\sigma)\le\Phi(\sigma')$.
    \end{enumerate}
    In both cases, equality implies $S=S'$.
  \end{claim}
  \begin{claimproof}
    The two layouts differ only in the order between the vertices of $B$ and the vertices of $M$.
    Hence, $\rk_{\sigma'}(w)=\rk_\sigma(w)+2\abs{N(w)\cap B}$ for $w\in M$ and $\rk_{\sigma'}(u)=\rk_\sigma(u)-2\abs{N(u)\cap M}$ for $u\in B$. All other ranks do not change.
    So, for every $X\subseteq V$,
    \[
      \Phi_{\sigma'}(X)-\Phi_\sigma(X)=4\paren[\big]{\abs{E(X\cap M,B)}-\abs{E(X\cap B,M)}}.
    \]
    If $B\subseteq S'$, the right-hand side is at most zero for $X=S'$, so $\Phi(\sigma')=\Phi_{\sigma'}(S')\le\Phi_\sigma(S')\le\Phi(\sigma)$.
    If $B\cap S=\emptyset$, the right-hand side is at least zero for $X=S$, so $\Phi(\sigma)=\Phi_\sigma(S)\le\Phi_{\sigma'}(S)\le\Phi(\sigma')$.
    
    If $\Phi(\sigma) = \Phi(\sigma')$, then in case (i) we have $\Phi_\sigma(S') = \Phi(\sigma)$ and in case (ii) we have $\Phi_{\sigma'}(S) = \Phi(\sigma')$, which forces $S = S'$ in both cases by the uniqueness of the maximizer.
  \end{claimproof}

  By \Cref{lem:canonical}, there are optimal canonical layouts.
  Among them, let $\sigma=(v_1,\dots,v_n)$ be one that minimizes the pair $(\Phi(\sigma),I(\sigma))$ lexicographically, where $I(\sigma)$ is the number of pairs $(u,w)$ of vertices such that $u$ precedes $w$ in $\sigma$, $u$ has label $\lplus$, and $w$ has label $\lminus$.

  Suppose for contradiction that some type $V_i$ crosses a valley $t \in [n-1]$ of $\sigma$, meaning that both $V_i \cap P_t$ and $V_i \setminus P_t$ are non-empty.
  By \Cref{obs:sametype}, $v_t$ and $v_{t+1}$ belong to distinct types, so no consecutive block of $V_i$ contains vertices on both sides of the gap between $v_t$ and $v_{t+1}$.
  Since $\sigma$ is canonical, $V_i$ must be an independent type with exactly two blocks, $B_1 \subseteq P_t$ and $B_2 \subseteq V \setminus P_t$.
  Accordingly, we decompose $\sigma$ as
  \[
    \sigma = P\,B_1\,M_1\,M_2\,B_2\,Q
    \qquad\text{such that } P_t = P \cup B_1 \cup M_1,
  \]
  where $M_1$ ends with $v_t$ (if non-empty) and $M_2$ starts with $v_{t+1}$ (if non-empty).
  Recall from~\eqref{eq:R} and~\eqref{eq:Rstep} that because $V_i$ is an independent type, $\kappa_i=0$ and $\Rk_i(x)$ is coordinate-wise non-increasing and independent of $x_i$.

  \emph{Case 1: $\Rk_i(x(P_t)) \ge 0$.}
  Define $\sigma' \coloneqq P\,M_1\,B_1\,M_2\,B_2\,Q$ by shifting $B_1$ immediately to the right of $M_1$.
  Because $x(P \cup M_1)$ and $x(P_t) = x(P \cup B_1 \cup M_1)$ agree outside the $i$-th coordinate, we have $\Rk_i(x(P \cup M_1)) = \Rk_i(x(P_t)) \ge 0$.
  Applying \Cref{lem:shift}~(i) shows that $\cwi{\sigma'} \le \cwi{\sigma}$ and that every vertex of $B_1$ has rank $\Rk_i(x(P \cup M_1)) = \Rk_i(x(P_t)) \ge 0$ in $\sigma'$, hence label $\lplus$ in $\sigma'$.
  Moreover, since $P \subseteq P_t$, every vertex of $B_1$ has rank $\Rk_i(x(P)) \ge \Rk_i(x(P_t)) \ge 0$ in $\sigma$, hence label $\lplus$ in $\sigma$ as well.
  Because $v_t$ has label $\lminus$ in $\sigma$ by definition of a valley, we have $v_t \notin B_1$, so $v_t \in M_1$ and $B_1$ moves past $v_t$.

  \emph{Case 2: $\Rk_i(x(P_t)) < 0$.}
  Define $\sigma' \coloneqq P\,B_1\,M_1\,B_2\,M_2\,Q$ by shifting $B_2$ immediately to the left of $M_2$.
  Since $\Rk_i(x(P_t)) < 0$, applying \Cref{lem:shift}~(ii) shows that $\cwi{\sigma'} \le \cwi{\sigma}$ and that every vertex of $B_2$ has rank $\Rk_i(x(P_t)) < 0$ in $\sigma'$, hence label $\lminus$ in $\sigma'$.
  Moreover, since $P_t \subseteq P_t \cup M_2$, every vertex of $B_2$ has rank $\Rk_i(x(P_t \cup M_2)) \le \Rk_i(x(P_t)) < 0$ in $\sigma$, hence label $\lminus$ in $\sigma$ as well.
  Because $v_{t+1}$ has label $\lplus$ in $\sigma$, we have $v_{t+1} \notin B_2$, so $v_{t+1} \in M_2$ and $B_2$ moves past $v_{t+1}$.

  For a visualization, see \Cref{fig:valley}.

  In both cases, $\sigma'$ is optimal since $\cwi{\sigma'} \le \cwi{\sigma} = \cwi{G}$.
  Furthermore, $\sigma'$ remains canonical: deleting a block cannot split any other block, inserting $B_1$ or $B_2$ between $v_t$ and $v_{t+1}$ cannot split a block of another type because $v_t$ and $v_{t+1}$ belong to distinct types, and $V_i$ still has at most two blocks.
  By \Cref{clm:potential}~(i) in Case~1 and \Cref{clm:potential}~(ii) in Case~2, we obtain $\Phi(\sigma') \le \Phi(\sigma)$.
  By the lexicographic minimality of $(\Phi(\sigma), I(\sigma))$, it follows that $\Phi(\sigma') = \Phi(\sigma)$, so \Cref{clm:potential} implies that every vertex has the same label in $\sigma'$ as in $\sigma$.

  Finally, we compare $I(\sigma')$ with $I(\sigma)$.
  Because every vertex has the same label in $\sigma'$ as in $\sigma$, a vertex pair $(u,w)$ can be counted by $I(\sigma')$ without being counted by $I(\sigma)$ only if $u$ precedes $w$ in $\sigma'$ whereas $w$ precedes $u$ in $\sigma$, $u$ has label $\lplus$, and $w$ has label $\lminus$.
  In Case~1, the only vertex pairs whose relative order changes are those between $B_1$ and $M_1$. Since every $b \in B_1$ has label $\lplus$ in both layouts, every pair counted by $I(\sigma')$ is already counted by $I(\sigma)$.
  Symmetrically, in Case~2, the only vertex pairs whose relative order changes are those between $M_2$ and $B_2$. Since every $b \in B_2$ has label $\lminus$ in both layouts, every pair counted by $I(\sigma')$ is already counted by $I(\sigma)$.
  Furthermore, the inequality $I(\sigma') \le I(\sigma)$ is strict in both cases: in Case~1, $v_t \in M_1$ has label $\lminus$, so every pair in $B_1 \times \{v_t\}$ is counted by $I(\sigma)$ but not by $I(\sigma')$; in Case~2, $v_{t+1} \in M_2$ has label $\lplus$, so every pair in $\{v_{t+1}\} \times B_2$ is counted by $I(\sigma)$ but not by $I(\sigma')$.
  Since $B_1$ and $B_2$ are non-empty, it follows that $I(\sigma') < I(\sigma)$, contradicting the lexicographic minimality of $(\Phi(\sigma), I(\sigma))$.
\end{proof}
    
\subsection{Algorithm}
In this section, we give an FPT algorithm for \cw parameterized by neighborhood diversity, i.e., we prove the following theorem:
\begin{restatable}{theorem}{thmnd}\label{thm:nd}
  \cw is \FPT when parameterized by neighborhood diversity.
\end{restatable}

Cut the layout of Lemma~\ref{lem:nocrossing} at all its valleys. Call the resulting non-empty intervals \emph{segments}. Each type lies wholly in one segment, so there are at most \(k\) segments. Within a segment, all \(\lplus\) vertices precede all \(\lminus\) vertices. Otherwise some consecutive pair would form a valley.
The largest cut within a segment lies after its last \(\lplus\) vertex. We call this gap its \emph{peak}. This convention picks the right end of a plateau.

To find an optimal layout, we enumerate the following choices.
    We guess a subset \(D\) of the independent types. Each type in \(D\) has two blocks, and every other type has one. If there are \(s\) independent types, there are \(2^s\) choices. For a fixed \(D\), the total number of blocks is \(b=k+|D|\le 2k\).
    Next, we guess the type of each of the \(b\) blocks in layout order. Each type in \(D\) occurs twice. Hence there are \(b!/2^{|D|}\) possible orders before discarding those in which two consecutive blocks belong to the same type. Write \(B_1,\ldots,B_b\) for the blocks in the guessed order.
    Finally, we guess the labels of the blocks. For an independent type, guess whether all its vertices have label \(\lplus\) or all have label \(\lminus\). 
    For a clique block there are at most three possibilities. All its vertices have label \(\lplus\), all have label \(\lminus\), or both labels occur with every \(\lplus\) vertex preceding every \(\lminus\) vertex.
    There are at most \(3^b\) choices of labels for the \(b\) blocks.

For each feasible guess in which no type crosses a valley, we solve one integer quadratic program per segment to minimize the cut size at its peak, then return a layout with the smallest maximum cut among all such guesses.
    
\begin{proof}[Proof of \Cref{thm:nd}]
Fix a guess described above. Since every block places all its \(\lplus\) vertices before its \(\lminus\) vertices, the guessed labels uniquely determine the valleys. Cutting at all valleys partitions \(B_1,\dots,B_b\) into segments, within each of which all \(\lplus\) vertices precede all \(\lminus\) vertices. We discard the guess if the two blocks of any type in \(D\) lie in different segments.

Consider one segment and let \(J\) be the set of indices of its blocks. For each \(j\in J\), write \(V_{i_j}\) for the type of \(B_j\). Let \(z_j^+\) and \(z_j^-\) count the vertices of \(B_j\) with labels \(\lplus\) and \(\lminus\), respectively: each count is a positive integer variable if that label occurs in \(B_j\) under the guess, and \(0\) otherwise. 

Let \(x_j\) be the count vector immediately after all preceding blocks and the first \(z_j^+\) vertices of \(B_j\), and let \(p\) be the count vector at the guessed peak, i.e., immediately after all preceding segments and the \(\lplus\) vertices of the current segment. Every type in an earlier segment contributes \(n_i\) to \(x_j\) and \(p\), every type in a later segment contributes \(0\), and every coordinate of \(x_j\) and \(p\) is an affine linear function of the variables \(z_j^+, z_j^-\).

We solve the following integer quadratic program (IQP) over positive integer variables \(z_j^+, z_j^-\) for the segment:
\begin{equation}\label{eq:nd-signed-program}
  \begin{aligned}
    \min\quad & F(p)\\
    \text{subject to}\quad
      & \sum_{\substack{j\in J\\i_j=i}}(z_j^++z_j^-)=n_i
          && \text{for each type \(V_i\) in the segment},\\
      & \Rk_{i_j}(x_j-e_{i_j})\ge 0
          && \text{for each \(j\in J\) with label \(\lplus\) in \(B_j\)},\\
      & \Rk_{i_j}(x_j)\le -1
          && \text{for each \(j\in J\) with label \(\lminus\) in \(B_j\)}.
  \end{aligned}
\end{equation}
The equality places all vertices of each type. The two inequalities check the rank of the last \(\lplus\) vertex and the first \(\lminus\) vertex of each block. Since ranks are non-increasing within a block, these checks enforce exactly the guessed labels. By \Cref{lem:FR}, \(F(p)\) is then the size of the largest cut in the segment.

If any segment program is infeasible, we discard the guess. Otherwise, because each type lies in one segment and the count vector at every valley is fixed, the minimizing assignments of the segments combine into a layout whose cutwidth equals the largest segment optimum. By \Cref{lem:nocrossing}, some guess describes an optimal canonical layout with no valley crossings, and its actual block label counts are feasible for every segment with peak cut at most \(\cwi{G}\). Choosing a retained guess with the smallest cutwidth therefore yields an optimal layout.

It remains to bound the running time. We first compute the types \(V_1,\dots,V_k\) and the type graph \(H\) in polynomial time via \Cref{lem:nd_types}. There are at most \(2^k(2k)!\,3^{2k}=2^{O(k\log(k+1))}\) guesses, and each surviving guess has at most \(k\) segments. Every type has either one block with at most two labels or two independent blocks with one label each, so the IQP~\eqref{eq:nd-signed-program} has at most \(2k\) variables. To express the objective as a homogeneous quadratic form, introduce integer variables \(u_i=p_i\) and \(v_i=n_i-u_i\) for \(i\in[k]\). By~\eqref{eq:F},
\[
  F(p)=\sum_{i\in[k]}\kappa_i u_i v_i
       +\sum_{ij\in E(H)}(u_i v_j+u_j v_i),
\]
so \(2F(p)\) has a symmetric matrix with entries in \(\{0,1\}\) and the same minimizers as \(F(p)\). By~\eqref{eq:R}, the resulting program has \(d\le 4k\) variables, \(O(k)\) linear constraints, and maximum absolute value at most 2 in the constraint matrix. Since all variables lie in \([0,n]\), the objective is bounded and the binary encoding length is \(L=O(k^2+k\log(n+1))\). Using Lokshtanov's algorithm~\cite[Theorem~1]{Lokshtanov15}, each segment program is solved in \(f(4k,2)L^{O(1)}\) time for some computable function \(f\), giving \(g(k)n^{O(1)}\) total running time for \cw where \(g\) is a computable function.

Lokshtanov's bound~\cite{Lokshtanov15} already suffices for fixed-parameter tractability. However, it should be noted that Zemmer~\cite{zemmer17phd} independently established fixed-parameter tractability for IQPs and that the recent preprint of Ari and Hildebrand~\cite{ari2026} further improved the parameterized running time.
\end{proof}

\section*{Declaration of Generative AI Use}

The authors worked together with GPT Astra to develop the proofs of the theorems.
Afterwards, the authors improved the proofs and the presentation of the paper with the help of ChatGPT, Gemini, and Claude.
The authors take full responsibility for the entire content.

\bibliography{references}

@article{GanianKO21,
  author  = {Robert Ganian and Fabian Klute and Sebastian Ordyniak},
  title   = {On Structural Parameterizations of the Bounded-Degree Vertex Deletion Problem},
  journal = {Algorithmica},
  volume  = {83},
  number  = {1},
  pages   = {297--336},
  year    = {2021},
  doi     = {10.1007/s00453-020-00758-8}
}

@article{DabrowskiJOO26,
  author  = {Konrad K. Dabrowski and Peter Jonsson and Sebastian Ordyniak and George Osipov},
  title   = {Algorithms and Complexity of Difference Logic},
  journal = {Journal of Computer and System Sciences},
  volume  = {159},
  pages   = {103780},
  year    = {2026},
  doi     = {10.1016/j.jcss.2026.103780}
}

@inproceedings{InamdarLSS23,
  author    = {Tanmay Inamdar and Daniel Lokshtanov and Saket Saurabh and Vaishali Surianarayanan},
  title     = {Parameterized Complexity of Fair Bisection: ({FPT}-Approximation meets Unbreakability)},
  booktitle = {31st Annual European Symposium on Algorithms (ESA 2023)},
  series    = {Leibniz International Proceedings in Informatics},
  volume    = {274},
  pages     = {63:1--63:17},
  year      = {2023},
  doi       = {10.4230/LIPIcs.ESA.2023.63}
}

@inproceedings{CharikarNN11,
  author    = {Moses Charikar and Alantha Newman and Aleksandar Nikolov},
  title     = {Tight Hardness Results for Minimizing Discrepancy},
  booktitle = {Proceedings of the Twenty-Second Annual ACM-SIAM Symposium on Discrete Algorithms},
  pages     = {1607--1614},
  year      = {2011},
  doi       = {10.1137/1.9781611973082.124}
}

@article{misra20,
  author       = {Neeldhara Misra and
                  Harshil Mittal},
  title        = {Imbalance parameterized by twin cover revisited},
  journal      = {Theor. Comput. Sci.},
  volume       = {895},
  pages        = {1--15},
  year         = {2021},
  doi          = {10.1016/J.TCS.2021.09.017},
}

@InProceedings{gima23,
  author =	{Gima, Tatsuya and Kim, Eun Jung and K\"{o}hler, Noleen and Melissinos, Nikolaos and Vasilakis, Manolis},
  title =	{{Bandwidth Parameterized by Cluster Vertex Deletion Number}},
  booktitle =	{IPEC},
  pages =	{21:1--21:15},
  year =	{2023},
  doi =		{10.4230/LIPIcs.IPEC.2023.21},
}

@inproceedings{GorznyB19,
  author       = {Jan Gorzny and
                  Jonathan F. Buss},
  title        = {Imbalance, Cutwidth, and the Structure of Optimal Orderings},
  booktitle    = {{COCOON}},
  pages        = {219--231},
  year         = {2019},
  doi          = {10.1007/978-3-030-26176-4_18}
}

@unpublished{gorzny21note,
  author = {Gorzny, Jan},
  title  = {"Imbalance, Cutwidth, and the Structure of Optimal Orderings" Errata},
  year   = {2021},
  url   = {https://jgorzny.ca/wp-content/uploads/2025/02/imbalance-errata.pdf}
}

@article{DiazPS02,
  author       = {Josep D{\'{\i}}az and
                  Jordi Petit and
                  Maria J. Serna},
  title        = {A survey of graph layout problems},
  journal      = {{ACM} Comput. Surv.},
  pages        = {313--356},
  year         = {2002}
}

@article{FellowsS89,
    author = {Michael R. Fellows and Sam Stueckle},
    title = {The Immersion Order, Forbidden Subgraphs and the Complexity of Network Integrity},
    journal = {Journal of Combinatorial Mathematics and Combinatorial Computing},
    year = 1989
}

@phdthesis{gorzny22phd,
  author  = {Gorzny, Jan},
  title   = {Related Orderings of AT-Free Graphs},
  school  = {University of Waterloo},
  year    = {2022},
  address = {Waterloo},
  url     = {https://hdl.handle.net/10012/18079}
}

@book{FlumG06,
  author       = {J{\"o}rg Flum and Martin Grohe},
  title        = {Parameterized Complexity Theory},
  publisher    = {Springer},
  year         = {2006},
  doi          = {10.1007/3-540-29953-X}
}

@article{Lenstra83,
  author       = {Hendrik W. Lenstra Jr.},
  title        = {Integer Programming with a Fixed Number of Variables},
  journal      = {Math. Oper. Res.},
  volume       = {8},
  number       = {4},
  pages        = {538--548},
  year         = {1983},
  doi          = {10.1287/MOOR.8.4.538},
}

@article{blin08,
title = {Fixed-parameter algorithms for protein similarity search under mRNA structure constraints},
journal = {Journal of Discrete Algorithms},
volume = {6},
number = {4},
pages = {618-626},
year = {2008},
doi = {10.1016/j.jda.2008.03.004},
author = {Guillaume Blin and Guillaume Fertin and Danny Hermelin and Stéphane Vialette},
}

@article{Chung85,
author = {Chung, Fan R. K.},
title = {On the Cutwidth and the Topological Bandwidth of a Tree},
year = {1985},
volume = {6},
number = {2},
issn = {0196-5212},
doi = {10.1137/0606026},
journal = {SIAM J. Algebraic Discrete Methods},
pages = {268–277},
numpages = {10}
}

@inproceedings{Leiserson80,
author = {Leiserson, Charles E.},
title = {Area-efficient graph layouts},
year = {1980},
doi = {10.1109/SFCS.1980.13},
booktitle = {Proceedings of the 21st Annual Symposium on Foundations of Computer Science},
pages = {270–281},
numpages = {12},
}

@inproceedings{Breuer77,
author = {Breuer, Melvin A.},
title = {A class of min-cut placement algorithms},
year = {1977},
booktitle = {Proceedings of the 14th Design Automation Conference},
pages = {284–290},
numpages = {7},
series = {DAC '77},
url = {https://dl.acm.org/citation.cfm?id=809144}
}

@article{Monien88,
title = {Min cut is NP-complete for edge weighted trees},
journal = {Theoretical Computer Science},
volume = {58},
number = {1},
pages = {209-229},
year = {1988},
doi = {10.1016/0304-3975(88)90028-X},
author = {B. Monien and I.H. Sudborough},
}

@article{Yannakakis85,
author = {Yannakakis, Mihalis},
title = {A polynomial algorithm for the min-cut linear arrangement of trees},
year = {1985},
volume = {32},
number = {4},
doi = {10.1145/4221.4228},
journal = {J. ACM},
pages = {950–988},
numpages = {39}
}

@mastersthesis{Bakken18,
  author       = {Olav Røthe Bakken},
  title        = {Arrangement Problems Parameterized by Neighbourhood Diversity},
  school       = {University of Bergen},
  year         = {2018},
  type         = {Master's thesis},
  url          = {https://hdl.handle.net/1956/18843},
}

@article{Thilikos05_1,
  author       = {Dimitrios M. Thilikos and
                  Maria J. Serna and
                  Hans L. Bodlaender},
  title        = {Cutwidth {I:} {A} linear time fixed parameter algorithm},
  journal      = {J. Algorithms},
  volume       = {56},
  number       = {1},
  pages        = {1--24},
  year         = {2005},
  doi          = {10.1016/J.JALGOR.2004.12.001}
}

@article{CyganLPPS14,
  author       = {Marek Cygan and
                  Daniel Lokshtanov and
                  Marcin Pilipczuk and
                  Michal Pilipczuk and
                  Saket Saurabh},
  title        = {On Cutwidth Parameterized by Vertex Cover},
  journal      = {Algorithmica},
  volume       = {68},
  number       = {4},
  pages        = {940--953},
  year         = {2014}
}

@article{Thilikos05_2,
title = {Cutwidth {II}: Algorithms for partial w-trees of bounded degree},
journal = {Journal of Algorithms},
volume = {56},
number = {1},
pages = {25-49},
year = {2005},
doi = {10.1016/j.jalgor.2004.12.003},
author = {Dimitrios M. Thilikos and Maria Serna and Hans L. Bodlaender}
}

@inproceedings{FellowsLMRS08,
  author       = {Michael R. Fellows and
                  Daniel Lokshtanov and
                  Neeldhara Misra and
                  Frances A. Rosamond and
                  Saket Saurabh},
  title        = {Graph Layout Problems Parameterized by Vertex Cover},
  booktitle    = {{ISAAC}},
  series       = {Lecture Notes in Computer Science},
  volume       = {5369},
  pages        = {294--305},
  publisher    = {Springer},
  year         = {2008},
  doi          = {10.1007/978-3-540-92182-0_28}
}

@article{GimaHKKO22,
  author       = {Tatsuya Gima and
                  Tesshu Hanaka and
                  Masashi Kiyomi and
                  Yasuaki Kobayashi and
                  Yota Otachi},
  title        = {Exploring the gap between treedepth and vertex cover through vertex integrity},
  journal      = {Theor. Comput. Sci.},
  volume       = {918},
  pages        = {60--76},
  year         = {2022},
  doi          = {10.1016/J.TCS.2022.03.021},
}

@article{Kurisu76,
  author  = {Kurisu, Tadashi},
  title   = {Two-Machine Scheduling under Required
             Precedence among Jobs},
  journal = {Journal of the Operations Research
             Society of Japan},
  volume  = {19},
  number  = {1},
  pages   = {1--12},
  year    = {1976}
}

@article{Lampis12,
  author       = {Michael Lampis},
  title        = {Algorithmic Meta-theorems for Restrictions of Treewidth},
  journal      = {Algorithmica},
  volume       = {64},
  number       = {1},
  doi          = {10.1007/S00453-011-9554-X},
  pages        = {19--37},
  year         = {2012}
}

@article{BiedlCGHW05,
  author  = {Biedl, Therese and Chan, Timothy and Ganjali, Yashar and
             Hajiaghayi, MohammadTaghi and Wood, David R.},
  title   = {Balanced vertex-orderings of graphs},
  journal = {Discrete Applied Mathematics},
  volume  = {148},
  number  = {1},
  pages   = {27--48},
  year    = {2005}
}

@article{KaraKW07,
  author  = {K{\'a}ra, Jan and Kratochv{\'i}l, Jan and Wood, David R.},
  title   = {On the complexity of the balanced vertex ordering problem},
  journal = {Discrete Mathematics \& Theoretical Computer Science},
  volume  = {9},
  number  = {1},
  pages   = {193--202},
  year    = {2007}
}

@article{LokshtanovMS13,
  author  = {Lokshtanov, Daniel and Misra, Neeldhara and Saurabh, Saket},
  title   = {Imbalance is fixed parameter tractable},
  journal = {Information Processing Letters},
  volume  = {113},
  number  = {19--21},
  pages   = {714--718},
  year    = {2013}
}

@misc{ganian22,
      title={Algorithmic Applications of Tree-Cut Width}, 
      author={Robert Ganian and Eun Jung Kim and Stefan Szeider},
      year={2022},
      eprint={2206.00752},
      archivePrefix={arXiv},
      primaryClass={cs.DS},
      url={https://arxiv.org/abs/2206.00752}, 
}

@article{Lokshtanov15,
  author       = {Daniel Lokshtanov},
  title        = {Parameterized Integer Quadratic Programming: Variables and Coefficients},
  journal      = {CoRR},
  doi          = {10.48550/ARXIV.1511.00310},
  volume       = {abs/1511.00310},
  year         = {2015}
}

@misc{ari2026,
      title={Bounded Integer Quadratic Programming through Parallelepiped Covers and Discrete Convic Optimization}, 
      author={Cinar Ari and Robert Hildebrand},
      year={2026},
      eprint={2609.17889},
      archivePrefix={arXiv},
      primaryClass={math.OC},
      url={https://arxiv.org/abs/2609.17889}, 
}

@phdthesis{zemmer17phd,
  author  = {Zemmer, Kevin},
  title   = {Integer Polynomial Optimization in Fixed Dimension},
  school  = {ETH Zurich},
  year    = {2017},
  url     = {https://doi.org/10.3929/ethz-b-000241796}
}

@misc{Jacobsen26,
      title={New Insights into the Parameterized Complexity of Cutwidth}, 
      author={Klara Jacobsen and Klaus Jansen and Lis Pirotton and Björn Schumacher},
      year={2026},
      eprint={2611.34501},
      archivePrefix={arXiv},
      primaryClass={cs.CC},
      url={https://arxiv.org/abs/2611.34501}, 
}

@article{vanBevernDFGR15,
  author  = {Ren{\'e} van Bevern and Rodney G. Downey and Michael R. Fellows and
             Serge Gaspers and Frances A. Rosamond},
  title   = {{Myhill}--{Nerode} Methods for Hypergraphs},
  journal = {Algorithmica},
  volume  = {73},
  number  = {4},
  pages   = {696--729},
  year    = {2015},
  doi     = {10.1007/s00453-015-9977-x}
}

@article{GroenlandJNW23,
  author       = {Carla Groenland and
                  Gwena{\"{e}}l Joret and
                  Wojciech Nadara and
                  Bartosz Walczak},
  title        = {Approximating Pathwidth for Graphs of Small Treewidth},
  journal      = {{ACM} Trans. Algorithms},
  volume       = {19},
  number       = {2},
  doi          = {10.1145/3576044},
  pages        = {16:1--16:19},
  year         = {2023}
}

@article{BodlaenderK96,
  author       = {Hans L. Bodlaender and
                  Ton Kloks},
  title        = {Efficient and Constructive Algorithms for the Pathwidth and Treewidth
                  of Graphs},
  journal      = {J. Algorithms},
  volume       = {21},
  number       = {2},
  doi          = {10.1006/JAGM.1996.0049},
  pages        = {358--402},
  year         = {1996}
}

@inproceedings{Gorzny20,
  author       = {Jan Gorzny},
  title        = {Computing Imbalance-Minimal Orderings for Bipartite Permutation Graphs and Threshold Graphs},
  booktitle    = {{COCOA}},
  series       = {Lecture Notes in Computer Science},
  volume       = {12577},
  pages        = {766--779},
  doi          = {10.1007/978-3-030-64843-5\_52},
  publisher    = {Springer},
  year         = {2020}
}

@article{Gadekar24,
  author  = {Ameet Gadekar},
  title   = {On the Parameterized Complexity of Compact Set Packing},
  journal = {Algorithmica},
  volume  = {86},
  number  = {11},
  pages   = {3579--3597},
  year    = {2024},
  doi     = {10.1007/s00453-024-01269-6}
}

@misc{Lee2026CutwidthTwinCover,
  author    = {Lee, Yoon-Jong},
  title     = {Exact Parameterized Complexity Dichotomy for Cutwidth
               Parameterized by Twin Cover: {W[1]}-Hardness, Polynomial
               Modular-Width Transfer, and a Matching {$n^{O(k^2)}$}
               {XP} Algorithm},
  year      = {2026},
  month     = dec,
  publisher = {Zenodo},
  version   = {1.0.0},
  doi       = {10.5281/zenodo.24873525},
  url       = {https://zenodo.org/records/24873525}
}

\end{document}